\documentclass[twocolumn,trackchanges]{aastex701}
\usepackage{makecell}
\usepackage{hyperref}
\usepackage[utf8]{inputenc}
\usepackage[T1]{fontenc}
\usepackage{capt-of}

\begin{document}

\title{The First ALMA Survey of the 380 GHz H$_{2}$O Line in High-redshift {\bf Strongly} Lensed HyLIRGs: Evidence for Maser Emission}

\author{C. Y. Kuo}
\affiliation{Physics Department, National Sun Yat-Sen University, No. 70, Lien-Hai Rd, Kaosiung City 80424, Taiwan, R.O.C  } 
\affiliation{Academia Sinica Institute of Astronomy and Astrophysics, P.O. Box 23-141, Taipei 10617, Taiwan, R.O.C.  }
\email{cykuo.tara@g-mail.nsysu.edu.tw}  

\author{C. Yang}
\affiliation{Department of Physics and Astronomy, Chalmers University of Technology, SE-412 96 Gothenburg, Sweden}
\email{yangcht@gmail.com} 

\author{Y. Hung}
\affiliation{ Physics Department, National Sun Yat-Sen University, No. 70, Lien-Hai Rd, Kaosiung City 80424, Taiwan, R.O.C  }
\email{c4023c4023@gmail.com}  

\author{R. Ca$\tilde{\rm n}$ameras}
\affiliation{Aix-Marseille Universit\'e, CNRS and CNES,
Laboratoire d'Astrophysique de Marseille,
38, rue Fr\'ed\'eric Joliot-Curie,
13388 Marseille, France}
\email{raoul.canameras@lam.fr}

\author{L. Zhang}
\affiliation{School of Astronomy and Space Science, Nanjing University, Nanjing 210023, People’s Republic of China }
\email{lei@smail.nju.edu.cn}

\author{C. Henkel}
\affiliation{Max-Planck Institut für Radioastronomie, Auf dem Hügel 69, 53121 Bonn, Germany}
\email{chenkel@mpifr-bonn.mpg.de}

\author{S. Martin}
\affiliation{European Southern Observatory, Alonso de Córdova, 3107, Vitacura, Santiago 763-0355, Chile}
\affiliation{Joint ALMA Observatory, Alonso de Córdova, 3107, Vitacura, Santiago 763-0355, Chile}
\email{sergio.martin@alma.cl}

\author{E. Gonz\'alez-Alfonso}
\affiliation{Universidad de Alcal\'a, Departamento de F\'{\i}sica y Matem\'aticas, Campus Universitario, 28871 Alcal\'a de Henares, Madrid, Spain}
\email{eduardo.gonzalez@uah.es}

\author{P. Cox}
\affiliation{Institut d'astrophysique de Paris, Sorbonne Universit\'e, CNRS, UMR 7095, 98 bis bd Arago, 75014 Paris, France}
\email{cox@iap.fr}

\author{M. D. Gorski}
\affiliation{Center for Interdisciplinary Exploration and Research in Astrophysics, Northwestern University, USA}
\email{mark.gorski@northwestern.edu}

\author{S. Aalto}
\affiliation{Department of Physics and Astronomy, Chalmers University of Technology, SE-412 96 Gothenburg, Sweden}
\email{saalto@chalmers.se}  

\author{A. Beelen}
\affiliation{Aix-Marseille Universit\'e, CNRS and CNES,
Laboratoire d'Astrophysique de Marseille,
38, rue Fr\'ed\'eric Joliot-Curie,
13388 Marseille, France}
\email{alexandre.beelen@lam.fr}  

\author{J. A. Braatz}
\affiliation{National Radio Astronomy Observatory, 520 Edgemont Road, Charlottesville, VA 22903, USA}
\email{jbraatz@nrao.edu}

\author{E. M. L. Humphreys}
\affiliation{European Southern Observatory (ESO), Karl-Schwarzschild-Str. 2, 85748 Garching bei München, Germany}
\email{ehumphre@eso.org}  

\author{R. J. Ivison}
\affiliation{Institute for Astronomy, University of Edinburgh, Royal Observatory, Blackford Hill, Edinburgh EH9 3HJ, UK}
\affiliation{School of Cosmic Physics, Dublin Institute for Advanced Studies, 31 Fitzwilliam Pl., Dublin D02 XF86, Ireland}
\email{rob.ivison@gmail.com}

\author{H. Messias}
\affiliation{European Southern Observatory, Alonso de Córdova, 3107, Vitacura, Santiago 763-0355, Chile}
\affiliation{Joint ALMA Observatory, Alonso de Córdova, 3107, Vitacura, Santiago 763-0355, Chile}
\email{hugo.messias@alma.cl} 

\author{R. Neri}
\affiliation{Institut de Radioastronomie Millim\'etrique (IRAM), 300 rue de la Piscine, 38406, Saint-Martin-d’H{\`e}res, France}
\email{neri@iram.fr} 

\author{A. Omont}
\affiliation{Institut d'astrophysique de Paris, Sorbonne Universit\'e, CNRS, UMR 7095, 98 bis bd Arago, 75014 Paris, France}
\email{omont@iap.fr} 

\author{ D. W. Pesce}
\affiliation{Center for Astrophysics $|$ Harvard \& Smithsonian, 60 Garden Street, Cambridge, MA 02138, USA}
\affiliation{Black Hole Initiative at Harvard University, 20 Garden Street, Cambridge, MA 02138, USA}
\email{dpesce@cfa.harvard.edu}

\author{C. M. V. Impellizzeri}
\affiliation{ASTRON, the Netherlands Institute for Radio Astronomy, Oude Hoogeveensedijk 4,
7991 PD Dwingeloo,
The Netherlands }
\email{impellizzeri@astron.nl}

\author{R. Raphael Gavazzi}
\affiliation{Aix-Marseille Universit\'e, CNRS and CNES,
Laboratoire d'Astrophysique de Marseille,
38, rue Fr\'ed\'eric Joliot-Curie,
13388 Marseille, France}
\email{raphael.gavazzi@lam.fr}  


\begin{abstract}

We present the first results from an ALMA survey of the 380 GHz ortho-H$_2$O
($4_{14}-3_{21}$) transition in twelve strongly lensed hyperluminous
infrared galaxies (HyLIRGs) at $z\sim1.8$--3.5. With only $\sim$1--3 hours of observing time per source, we detect the line in nine galaxies, with a tentative detection in one additional source and nondetections in the remaining two, demonstrating that this transition is strong and readily detectable in high-redshift lensed HyLIRGs. To investigate whether the detected 380 GHz emission contains a maser contribution, we compare the spectral and spatial properties of the 380 GHz emission with thermal molecular tracers and the dust continuum, reconstruct the source-plane distribution of the 380 GHz line through lens modeling, and examine the H$_2$O--infrared luminosity relation. Among the nine robust detections, seven differ significantly from the thermal tracers in either spectral profile or spatial distribution, while five show significant spatial offsets from the dust continuum. Lens modeling further reveals compact emitting regions in four of these five sources, with characteristic sizes of $\sim80$--400 pc. The 380 GHz H$_2$O--infrared luminosity relation also exhibits substantially larger intrinsic scatter than those of
thermal submillimeter H$_2$O transitions. Taken together, these diagnostics
indicate that the 380 GHz emission in most detected galaxies cannot be
explained solely by thermal excitation and likely includes a significant contribution from maser emission, supporting the potential of this transition as a probe
of compact nuclear activity in high-redshift galaxies.

\end{abstract}



\section{Introduction} 

Water megamasers provide one of the most powerful and direct probes of the immediate environments of supermassive black holes (SMBHs). In the local Universe, the canonical 22 GHz H$_{2}$O maser emission is frequently found in sub-parsec-scale circumnuclear disks \citep[e.g.][]{hmg99, argon07,kuo11} around the central SMBHs of nearby active galactic nuclei (AGNs). Since the masing gas in these disks follows nearly Keplerian rotation \citep[e.g.][]{reid09,gao16, gao17, dom20b}, very long baseline interferometry (VLBI) observations of H$_{2}$O masers enable precise modeling of the disk geometry and kinematics, yielding direct geometric distance measurements independent of standard candles \citep[e.g.][]{reid13,kuo13, kuo15, gao16}. Such measurements provide a robust and independent determination of the Hubble constant ($H_{0}$), offering an important consistency check on the current Hubble tension problem \citep[e.g.][]{verde19,dom20a,riess2020,valentino2021, suyu26}. Furthermore, H$_{2}$O megamaser disks enable highly accurate measurements of SMBH masses ($M_{\rm BH}$), providing unique insights into the growth of SMBHs and their co-evolution with their host galaxies \citep[e.g.][]{kuo11,kh13, gre16,gao17}. 

Despite their tremendous scientific potential, searches for 22 GHz H$_{2}$O megamasers have remained largely confined to galaxies at $z\lesssim0.05$ \citep[e.g.][]{kuo18,kuo20,rosenthal2020,kuo2025}. Surveys at cosmological distances have been extremely limited. In particular, searches for 22 GHz H${2}$O megamasers have targeted only $\sim$6 strongly lensed systems at high redshifts (i.e. $z>1$) over the past three decades \citep{impellizzeri08, Mckean2011}, with only one robust detection in MG J0414$+$0534 \citep{impellizzeri08}, a lensed quasar at $z=2.64$. The lack of large-scale H$_{2}$O megamaser surveys at high redshifts is largely due to the fact that the 22 GHz H$_{2}$O maser transition is expected to be intrinsically weak and therefore difficult to detect at high redshifts. As a result, even including the two recent tentative detections of 380 GHz H$_{2}$O maser emission at $z\sim3.7$ \citep{yang2023}, only $\sim$3 detections have been reported to date. The small number of high-z maser detections significantly hinders the application of H$_{2}$O megamasers to studies of SMBHs and cosmology in the early Universe.

One promising avenue for overcoming these observational challenges and extending H$_2$O megamaser studies into the early Universe is to search for 380 GHz ($4_{14}-3_{21}$) ortho-H$_2$O masers in strongly lensed hyperluminous infrared galaxies (HyLIRGs). Similar to the well-known 22 GHz maser line, the 380 GHz maser transition involves the \textit{backbone} levels, which are expected to produce strong maser emission \citep[e.g.][]{deJong1973,neufeld1991,gray16}. In addition, recent observations have demonstrated that the flux density of this transition can be comparable to or higher than the well-known 22 GHz H$_2$O maser \citep{yang2023,tarchi2024}. While the 380 GHz transition lies in a frequency range of strong
atmospheric opacity \citep{gray16}, preventing its observation in
low-redshift or local sources with ground-based telescopes, at high redshifts
the line is shifted into atmospheric windows accessible to facilities
such as the NOrthern Extended Millimeter Array \citep[NOEMA;][]{yang2023} and the Atacama Large Millimeter/submillimeter Array 
\citep[ALMA;][]{kuo2019,stacey2020}. If maser emission from this transition is present in strongly lensed high-redshift galaxies, gravitational lensing can further amplify the flux densities of intrinsically faint maser emission by more than an order of magnitude, bringing otherwise undetectable high-redshift megamasers within the sensitivity limits of current facilities \citep{yang2023}. 

A recent stacking analysis of 78 high-redshift dusty star-forming galaxies \citep{reuter2023} demonstrated that the 380 GHz H$_2$O line is among the most prominent and ubiquitous submillimeter H$_2$O transitions in high-redshift galaxies, suggesting that this line may, on average, be readily detectable in high-z HyLIRGs. While detection of the 380 GHz line does not by itself imply a maser origin, as the transition can also arise from thermal excitation, there are physical reasons to expect maser excitation in high-z HyLIRGs. In particular, a significant fraction of HyLIRGs are thought to host deeply embedded AGNs \citep{Ivison2019}, and these galaxies contain enormous reservoirs of warm and dense molecular gas and exhibit extreme infrared luminosities \citep[e.g.][]{cnc2014}. These properties may provide favorable conditions for exciting the 380 GHz H$_2$O transition into maser emission \citep{gray16,kuo18,kuo20}. 

This possibility has received observational support from recent detections of the 380 GHz H$_2$O line in the strongly lensed galaxies APM 08279+5255 ($z=3.91$) and NCv1.143 ($z=3.57$), where the 380 GHz emission was found to be significantly brighter than the canonical 22 GHz transition and to exhibit line profiles distinct from those of thermal molecular gas tracers \citep{yang2023}. Therefore, the 380 GHz line has emerged as one of the most promising candidates for maser studies 
in the distant Universe.

Finally, it is interesting to note that the 380 GHz transition falls within the 3 mm observing band of the Global Millimeter VLBI Array (GMVA) at $z\gtrsim3$, making it an especially attractive target for future millimeter VLBI observations. If feasible, such observations could deliver angular resolutions of $\sim20-40$ $\mu$as, allowing the rotation curves of high-z maser disks to be resolved \citep{kuo2024}. This would enable direct dynamical measurements of SMBH masses and geometric distances in the early Universe.

In this paper, we present the results from our ALMA survey of the 380 GHz H$_{2}$O line toward 12 lensed HyLIRGs at $z\sim1.8$--3.5, focusing on the detection and origin of the H$_2$O emission; the properties of other molecular lines detected in the survey will be presented in subsequent work. We report a remarkably high detection rate of the 380 GHz H$_2$O line and present multiple lines of evidence suggesting that the majority of the 380 GHz H$_{2}$O detections may contain a maser component. In Section 2, we describe the sample selection, observations, and data reduction. Section 3 introduces the characteristics of the 380 GHz H$_2$O transition and the observational diagnostics of maser emission. In Section 4, we present the observational results. Section 5 discusses the nature of the detected H$_2$O emission and examines the evidence for maser emission. Section 6 summarizes our conclusions.
Throughout this paper, we adopt a spatially flat $\Lambda$CDM cosmology with $\rm H_0 = 69.6$~$\rm km \, s^{-1}$~$\rm Mpc^{-1}$, $\rm \Omega_\Lambda = 0.714$ and $\rm \Omega_M = 0.286$ \citep{bennett2014}.

\section{Observation and Data Reduction} \label{sec:cite}
\subsection{Sample Selection}

To conduct the first systematic search for the 380 GHz H$_{2}$O line
in high-redshift galaxies, we selected luminous strongly gravitationally lensed
galaxies as our parent sample. Large samples of such galaxies have become
available through wide-area far-infrared and millimeter surveys, most
notably those conducted with Herschel
\citep[e.g.][]{bu13,yang2013,yang2016,yang2017}, Planck \citep[e.g.][]{Canameras2015}, and the South Pole
Telescope \citep[e.g.][]{spilker2016,reuter2020}. These surveys identified
hundreds of exceptionally bright submillimeter galaxies through simple
flux-density selection (typically $S_{500\,\mu{\rm m}}\gtrsim100$ mJy;
\citealt{bu13,vieira2013}).

Owing to the steepness of the number counts (the number of galaxies at a given brightness) of dusty star-forming galaxies at these wavelengths, intrinsically bright unlensed sources are rare at these flux densities, and the observed population is therefore dominated by strongly gravitationally lensed systems \citep[e.g.][]{negrello2010,vieira2013}. Subsequent spectroscopic follow-up observations have established a large sample of strongly lensed galaxies at redshifts of $z\sim2-5$ with secure redshifts and well-constrained gravitational lens models \citep[e.g.][]{bu13, calanog2014,Canameras2018,spilker2016}. In addition, these sources also have robust measurements of their total infrared luminosities ($L_{\rm IR}$), providing an ideal parent sample for our maser survey \citep[e.g.][]{bu13,spilker2016}.

In light of the nearly linear correlation between water line luminosity $L_{\rm H_{2}O}$ and the total infrared luminosity $L_{\rm IR}$ found for submillimeter H$_{2}$O transitions \citep{yang2013,yang2016}, we select our sample by first estimating the expected observed flux of the 380 GHz H$_{2}$O line for potential targets by scaling from the previously detected 380 GHz lines in APM 08279+5255 and NCv1.143 \citep{yang2023} using the observed 350 $\mu$m flux density. For high-redshift dusty galaxies, the observed 350 $\micron$ band probes the rest-frame far-infrared emission near the dust SED peak, making $S_{350}$ a useful proxy for the observed infrared luminosity \citep[e.g.,][]{galametz2013}. We therefore prioritized bright 350 $\micron$ sources and adopted $S_{350\,\mu{\rm m}}\gtrsim250$ mJy as our selection threshold. For observability purposes at the ALMA latitude, we further required $\delta < +30^{\circ}$ to ensure sufficiently high source elevations during the ALMA observations.

We also restricted our sample to intrinsic hyperluminous infrared galaxies (HyLIRGs), defined as galaxies with intrinsic infrared luminosities $L_{\rm IR}>10^{13} L_\odot$ \citep[e.g.][]{cnc2014}. This additional criterion ensures that our targets are intrinsically luminous systems rather than sources whose high observed flux densities result primarily from strong gravitational magnification. HyLIRGs are also believed to have the highest probability of hosting deeply embedded AGNs \citep[e.g.][]{Ivison2019}, making them particularly promising targets for a survey of disk megamasers \citep[e.g.][]{castangia19,kuo20}. 

Finally, we selected HyLIRGs for which the redshifted 380 GHz transition
is observable with ALMA Bands 3 or 4. This requirement restricts the
accessible redshift ranges to $z=2.28$--3.52 for Band 3 and
$z=1.34$--2.04 for Band 4\footnote{At still higher redshifts, the 380 GHz transition can in principle be observed with ALMA Bands 1 and 2, which were not available when our ALMA proposal was prepared.}. These selection criteria yielded a final
sample of 12 targets, whose basic properties are summarized in Table~\ref{tab:basic_property}.


\begin{deluxetable}{llcccccc}
\tablewidth{\linewidth}
\tablewidth{0 pt}

\tablecaption{Properties of the Selected Sources}
\tablehead{
\colhead{IAU} & \colhead{Short} & \colhead{RA} & \colhead{DEC} & 
\colhead{Redshift} & \colhead{$\mu$} & \colhead{Ref.1} & \colhead{Ref.2} \\
\colhead{Name} & \colhead{Name} & \colhead{(J2000)} & \colhead{(J2000)} & 
\colhead{} & \colhead{} & \colhead{} & \colhead{}
}

\startdata
\noalign{\vspace{3pt}}
\makecell[l]{H-ATLAS J084933.4$+$021443} & G09v1.124 & 08:49:33.40 & $+$02:14:43.0 & 2.410 & $6.9 \pm 0.6$ & Y16 & C14 \\[1.5ex]
\makecell[l]{H-ATLAS J141351.9$-$000026} & G15v2.235 & 14:13:51.90 & $-$00:00:26.0 & 2.478 & $1.8 \pm 0.3$ & Y17 & H12 \\[1.5ex]
\makecell[l]{H-ATLAS J132859.2$+$292327} & NAv1.177 & 13:28:59.27 & $+$29:23:26.9 & 2.778 & \nodata & Y16 & B13 \\[1.5ex]
\makecell[l]{H-ATLAS J113526.2$-$014605} & G12v2.43 & 11:35:26.40 & $-$01:46:06.0 & 3.128 & \nodata & Y16 & C14 \\[1.5ex]
\makecell[l]{H-ATLAS J114637.9$-$001132} & G12v2.30 & 11:46:38.00 & $-$00:11:32.0 & 3.259 & $9.5 \pm 0.6$ & Y17 & C14 \\[1.5ex]
\makecell[l]{WISEA J105353.15$+$055618.8} & PLCK G244.8+54.9 & 10:53:53.13 & +05:56:18.8 & 3.005 & $21.8 \pm 0.6$ & C18 & C17,C18 \\[1.5ex]
\makecell[l]{PLCK G231.3$+$72.2} & PLCK G231.3$+$72.2 & 11:39:21.70 & $+$20:24:51.0 & 2.859 & $7.9 \pm 0.3$ & C18 & C18 \\[1.5ex]
\makecell[l]{SPT-S J002706$-$5007.4} & SPT0027$-$50 & 00:27:06.54 & $-$50:07:19.8 & 3.444 & $5.49 \pm 0.43$ & R23 & S16 \\[1.5ex]
\makecell[l]{SPT-S J012507$-$4723.8} & SPT0125$-$47 & 01:25:07.08 & $-$47:23:56.0 & 2.515 & $5.47 \pm 0.76$ & A16 & S16 \\[1.5ex]
\makecell[l]{SPT-S J235434$-$5815.1} & SPT2354$-$58 & 23:54:34.28 & $-$58:15:08.4 & 1.867 & $6.29 \pm 0.36$ & \nodata & S16 \\[1.5ex]
\makecell[l]{[HB89] 1413$+$117} & Cloverleaf & 14:15:46.24 & $+$11:29:43.7 & 2.558 & 11.0 & J19 & V03 \\[1.5ex]
\makecell[l]{H-ATLAS J090302.9$-$014127} & SDP17b & 09:03:03.02 & $-$01:41:26.9 & 2.305 & $4.9 \pm 0.7$ & O11 & B13 \\[1.5ex]
\noalign{\vspace{3pt}}
\enddata

\tablecomments{
Column (1): IAU designation of the source;
Column (2): short name adopted throughout this paper;
Columns (3) and (4): right ascension and declination, respectively, as reported in NED;
Column (5): spectroscopic redshift adopted from the literature;
Column (6): gravitational lensing magnification factor;
Column (7): reference for the spectroscopic redshift;
Column (8): reference for the lens model.\\
References~---~
(Y16) \citet{yang2016};
(Y17) \citet{yang2017};
(C17) \citet{Canameras2017};
(C18) \citet{Canameras2018};
(R23) \citet{reuter2023};
(A16) \citet{Aravena16};
(J19) \citet{Jarugula19};
(O11) \citet{Omont2011};
(C14) \citet{calanog2014};
(H12) \citet{Harris12};
(B13) \citet{bu13};
(B22) \citet{Berman22};
(S16) \citet{spilker2016}
(V03) \citet{venturini2003}
}

\label{tab:basic_property}
\end{deluxetable}


\subsection{ALMA observation}

Our high-redshift survey of the 380 GHz H$_{2}$O line was conducted
with ALMA in Bands 3 and 4 between 2023 January 10 and March 21 as part
of Cycle 9 (Project ID: 2022.1.00172.S). Each of the twelve sources was
observed in $\sim1$--3 execution blocks to achieve the required
sensitivity of $\sim0.2$ mJy for a velocity resolution of
$\sim50$ km~s$^{-1}$. The ALMA correlator was configured with four
spectral windows (SPWs), each consisting of 960 channels over a total
bandwidth of 1.875 GHz. The channel width was 1.953125 MHz,
corresponding to a velocity resolution of $\sim5.5$ km~s$^{-1}$.
This resolution is comparable to the typical linewidth of an individual
22 GHz H$_{2}$O maser feature
\citep[i.e., $\sim2$--3 km~s$^{-1}$ without blending; e.g.][]{kuo13,gao16},
allowing us to search for narrow maser features in high-redshift sources.

For each target, one of the four SPWs was centered on the redshifted
380 GHz H$_{2}$O line. The remaining SPWs were placed at frequencies that
maximize the possibility of detecting other molecular transitions commonly
observed in HyLIRGs, including, where accessible, CO(3--2), HCN(5--4), and HCO$^+$(5--4), with rest frequencies of 345.795, 443.116, and 445.903 GHz, respectively
\citep[e.g.][]{yang2023}. 
These additional molecular lines provide
thermal tracers for comparison with the 380 GHz line and can also be
used to investigate the physical conditions and chemistry of these
high-redshift HyLIRGs. For nine of the twelve sources, one SPW was also
placed to cover a rotational transition of the water isotopologue 
H$_2^{18}$O($4_{14}$--$3_{21}$) at a rest frequency of $\sim390.607$ GHz. 
Detection of H$_2^{18}$O can provide constraints on its abundance and potentially the initial mass function of high-redshift submillimeter galaxies \citep{yang2019}. In addition, if detected, the H$_2$O/H$_2^{18}$O line ratio may provide additional constraints on the optical depth and excitation conditions of the 380 GHz H$_2$O emission, and hence on the possible contribution from maser amplification \citep{martin2011}.


\begin{deluxetable}{lccccclcccc}
    \tablewidth{\linewidth}
    \tablewidth{0 pt}
    \tabletypesize{\footnotesize}
    \tablecaption{ALMA Observational Parameters and Sensitivities}
    \tablehead{
        \colhead{Source} & \colhead{Redshift} & \colhead{$\nu_{\rm spw1}$} & \colhead{$\nu_{\rm spw2}$} & \colhead{$\nu_{\rm spw3}$} & \colhead{$\nu_{\rm spw4}$} & \colhead{Synthesized Beam} & \colhead{$t_{obs}$} & \colhead{$t_{target}$} & \colhead{Sensitivity} &\colhead{380 GHz H$_2$O} \\[-1.2ex]
        \colhead{Name} & \colhead{} & \colhead{(GHz)} & \colhead{(GHz)} & \colhead{(GHz)} & \colhead{(GHz)} & 
        \colhead{(arcsec, deg)} & \colhead{(hr)} & \colhead{(hr)} &
        \colhead{($\mu$Jy$/$beam)} & \colhead{Detection}
    }

\startdata
\noalign{\vspace{3pt}}
G09v1.124 & 2.410 & 99.9 & 101.7 & \textbf{111.8} & 113.8 & $1.0 \times 0.9,\ -88.8$ & 2.66 & 1.84 & 10 & Tentative \\
G15v2.235 & 2.478 & 97.7 & 99.5 & \textbf{109.6} & 111.6 & $1.1 \times  0.9,\ -77.7$ & 3.40 & 2.47 & 11 & No \\
NAv1.177 & 2.778 & 88.9 & 90.8 & \textbf{100.9} & 102.9 & $1.2 \times  0.8,\ -11.4$ & 2.26 & 1.48 & 13 & Yes \\
G12v2.43 & 3.128 & \textbf{92.1} & 94.1 & 104.3 & 106.1 & $0.9 \times  0.7,\ \phantom{-}58.2$ & 2.71 & 1.89 & 9.0 & Yes \\
G12v2.30 & 3.259 & \textbf{89.3} & 91.3 & 101.4 & 103.3 & $1.2 \times  1.0,\ -71.8$ & 2.25 & 1.65 & 9.7 & Yes \\
PLCK G244.8+54.9 & 3.005 & \textbf{95.0} & 97.0 & 107.1 & 109.0 & $1.0 \times  1.0,\ -68.7$ & 1.00 & 0.70 & 14 & Yes \\
PLCK G231.3+72.2 & 2.859 & 87.0 & 88.7 & \textbf{98.8} & 100.7 & $1.3 \times  1.1,\ -3.8$ & 2.04 & 1.41 & 13 & No \\
SPT0027-50 & 3.444 & \textbf{85.6} & 87.5 & 97.6 & 99.5 & $1.3 \times  1.1,\ -49.1$ & 1.82 & 1.40 & 10 & Yes \\
SPT0125-47 & 2.515 & 94.7 & 96.2 & 106.5 & \textbf{108.2} & $1.1 \times  1.0,\ \phantom{-}52.7$ & 1.05 & 0.76 & 13 & Yes \\
SPT2354-58 & 1.867 & \textbf{132.6} & 134.5 & 144.5 &  146.4 & $0.8 \times  0.7,\ -18.3$ & 1.45 & 0.98 & 13 & Yes \\
Cloverleaf & 2.558 & 95.2 & 97.1 & \textbf{107.2} & 109.2 & $1.1 \times  1.0,\ -37.2$ & 2.16 & 1.55 & 12 & Yes \\
SDP17b & 2.305 & 101.2 & 102.9 & 113.2 & \textbf{114.9} & $1.0 \times 0.9,\ -83.5$ & 3.27 & 2.51 & 12 & Yes
\enddata

\tablecomments{
Column (1): Source name;
Column (2): spectroscopic redshift;
Columns (3)--(6): observed central frequencies of the four spectral windows
($\nu_{\rm spw1}$--$\nu_{\rm spw4}$) in our ALMA observations, with the
boldface value indicating the spectral window (SPW) containing the redshifted
380 GHz H$_2$O line;
Column (7): synthesized beam of the continuum image produced by combining
all four SPWs using multi-frequency synthesis (MFS);
Column (8): total observing duration ($t_{\mathrm{obs}}$);
Column (9): total on-target integration time ($t_{\mathrm{target}}$);
Column (10): rms sensitivity of the combined continuum image;
Column (11): 380 GHz H$_2$O line detection status.
}

\end{deluxetable}\label{tab:observing_parameters}


\subsection{Data Reduction}
We reduced the ALMA data using the Common Astronomy Software Applications
package \citep[CASA;][]{McMullin2007}. For each source, we began by
restoring the calibrated measurement sets from the raw data and the quality assured calibration tables provided by ALMA. After
splitting out the science target from each execution block, we identified
line-free channels based on inspection of the quality-assured data products provided by ALMA and
performed continuum subtraction using the CASA task \texttt{uvcontsub}.

We imaged the continuum emission using the CASA task \texttt{tclean},
combining data from all four spectral windows to maximize the
signal-to-noise ratio (SNR). We adopted Briggs weighting with a robust
parameter of 0.5, resulting in an angular resolution of
$\sim1\arcsec$ for all sample sources. After primary-beam correction, the
typical rms noise near the field center of the continuum images was $\sim0.01$ mJy beam$^{-1}$.

To search for molecular line emission, we constructed a spectral cube
for each of the four spectral windows using \texttt{tclean}. We adopted
natural weighting to maximize the sensitivity to line emission, resulting
in a typical $1\sigma$ rms noise level of 0.45 mJy beam$^{-1}$ per 1.953 MHz
channel. To compare the morphology of the 380 GHz line with those of the
dust continuum and thermal molecular tracers, we also constructed moment-0 maps. During construction
of the moment-0 maps, we applied a $1\sigma$ clipping threshold to
improve the dynamic range of the integrated emission maps. We then
extracted the 380 GHz line spectra using the Cube Analysis and Rendering
Tool for Astronomy (CARTA) by integrating the emission over regions
defined from the detected 380 GHz emission in the moment-0 maps.

Initial inspection of the unsmoothed spectra for the 380 GHz line showed that most line detections were significant at only a few $\sigma$. In addition, several spectra exhibited a broad component (e.g., FWHM $\sim500$ km~s$^{-1}$) together with tentative narrow features (e.g., FWHM $<100$ km~s$^{-1}$). While some of these narrow features may arise from noise fluctuations rather than astrophysical emission, others could result from blends of multiple maser components. To enhance the visibility of both broad and narrow components, we sought a compromise between SNR and spectral resolution by avoiding overly aggressive spectral smoothing that could suppress intrinsically narrow maser features. Specifically, we first spectrally binned the data and then applied boxcar smoothing. The binning and smoothing kernels were chosen empirically to improve the SNR of the broad emission while retaining sensitivity to narrow spectral features. The adopted binning and smoothing kernel sizes for each source are indicated in the spectra presented in Section~\ref{sec:results}.

\setlength{\tabcolsep}{10pt}

\begin{deluxetable}{lcccccc}
    \tablewidth{0 pt}
    \tablecaption{Continuum measurements and spectral indices}
    \tablehead{
        \colhead{Source} & $S_{\nu,\rm spw1}$ &  $S_{\nu,\rm spw2}$ & $S_{\nu,\rm spw3}$  & $S_{\nu,\rm spw4}$  &\colhead{$F_{\rm 100}$} & \colhead{$\alpha$} \\[-1.2ex]
        \colhead{} &  \colhead{(mJy)} &  \colhead{(mJy)} & \colhead{(mJy)} & \colhead{(mJy)} & \colhead{(mJy)} & \colhead{}
    }

\startdata
\noalign{\vspace{3pt}}
G09v1.124 & $0.53\pm0.05$ & $0.57\pm0.06$ & $0.71\pm0.09$ & $0.70\pm0.09$ & $0.54\pm0.04$ & $2.3\pm1.0$ \\
G15v2.235 & $0.44\pm0.03$ & $0.39\pm0.05$ & $0.56\pm0.06$ & $0.44\pm0.13$ & $0.45 \pm 0.02$ & $1.9\pm1.1$ \\
NAv1.177 & $0.44\pm0.13$ & $0.79\pm0.08$ & $1.12\pm0.10$ & $1.27\pm0.08$ & $1.11\pm0.06$ & $4.3\pm0.9$ \\
G12v2.43 & $0.68\pm0.04$ & $0.78\pm0.05$ & $1.17\pm0.05$ & $1.19\pm0.07$ & $0.97\pm0.03$ & $4.1\pm0.4$ \\
G12v2.30 & $0.96\pm0.09$ & $1.03\pm0.07$ & $1.33\pm0.08$ & $1.80\pm0.10$ & $1.45\pm0.05$ & $3.9\pm1.2$\\
PLCK\_G244.8+54.9 & $2.59\pm0.12$ & $2.78\pm0.09$ & $3.89\pm0.13$ & $4.35\pm0.14$ & $3.11\pm0.06$ & $3.7\pm0.3$ \\
PLCK\_G231.3+72.2 & $0.81\pm0.09$ & $1.07\pm0.12$ & $1.39\pm0.21$ & $1.59\pm0.22$ & $1.52\pm0.16$ & $3.9\pm1.0$\\
SPT0027-50 & $0.89\pm0.07$ & $1.08\pm0.07$ & $1.53\pm0.08$ & $1.60\pm0.15$ & $1.67\pm0.85$ & $3.6\pm0.5$ \\
SPT0125-47 & $1.39\pm0.15$ & $1.44\pm0.11$ & $2.11\pm0.11$ & $2.27\pm0.15$ & $1.68\pm0.07$ & $3.7\pm0.6$ \\
SPT2354-58 & $1.86\pm0.07$ & $1.93\pm0.06$ & $2.51\pm0.06$ & $2.68\pm0.07$ & $0.65\pm0.08$ & $3.7\pm0.4$ \\
Cloverleaf & $0.58\pm0.09$ & $0.53\pm0.11$ & $0.68\pm0.12$ & $0.63\pm0.09$ & $0.59\pm0.05$ & $1.0\pm1.3$\\
SDP17b & $0.58\pm0.04$ & $0.61\pm0.05$ & $0.91\pm0.05$ & $0.96\pm0.07$ & $0.55\pm0.03$ & $4.0\pm0.6$
\enddata

\tablecomments{Column (1): Source name;
Columns (2)--(5): continuum flux densities measured in the four spectral windows;
Column (6): flux density $F_{100}$ derived from the best-fit power-law continuum
model, $S_\nu = F_{100}(\nu/\nu_{100})^\alpha$, where $\nu_{100}$ is the
frequency corresponding to an observed-frame wavelength of 100~GHz;
Column (7): spectral index $\alpha$ derived from the best-fit power-law model.}

\end{deluxetable}
\label{tab:flux_measurement}
\setlength{\tabcolsep}{6pt}

\section{Characteristics and Observational Diagnostics of 380 GHz H$_2$O Maser Emission}
\label{sec:maser_diagnostics}

\subsection{The Characteristics of the 380 GHz H$_{2}$O line}
The 380 GHz ($4_{14}-3_{21}$) H$_2$O transition has a rest frequency\footnote{The uncertainty of the 380 GHz H$_{2}$O line is 0.1 kHz \citep{Ubachs2024}.}
of 380.1973598 GHz \citep{gray16}, and its upper and lower
energy levels lie approximately 323 and 305 K
above the ground state, respectively. As shown by \citet{gray16}, the 380 GHz line is
predicted to be one of the prominent H$_2$O maser transitions
\citep{neufeld1991,gray16}. The maser excitation
of this transition can occur over molecular gas densities of
$n_{\rm H_{2}}\sim10^{7}$--$10^{10}$ cm$^{-3}$ and kinetic temperatures
of $T_{\rm K}\sim400$--2000 K, assuming a typical shock-enhanced fractional H$_2$O
abundance of $3\times10^{-5}$. Since the physical conditions favorable
for 380 GHz maser excitation overlap substantially with those for the
22 GHz H$_2$O maser, the two maser transitions may coexist in the same
environment. Thus, environments capable of producing strong 22 GHz
megamaser emission, such as the highly obscured or Compton-thick AGNs \citep[see][]{castangia19, kuo20}, may also produce prominent 380 GHz maser emission \citep[e.g.][]{tarchi2024}.

We note that modeling of the CO spectral-line energy distributions (SLEDs) of high-redshift HyLIRGs by \citet{yang2017} suggests typical molecular gas densities of $n_{\rm H_{2}}\sim10^{2.5}$--$10^{4.1}$ cm$^{-3}$, with the majority of the sources having $T_{\rm K}<400$ K. These values suggest that the bulk molecular gas associated with star formation in high-redshift HyLIRGs generally does not reach the densities and temperatures favorable for 380 GHz maser excitation. The 380 GHz line can nevertheless arise as thermal emission from this gas. In contrast, compact regions containing much warmer and denser molecular gas, such as those associated with deeply embedded AGNs in HyLIRGs, may provide the conditions required for maser excitation.


\subsection{Observational Diagnostics}
Extragalactic H$_2$O masers are conventionally classified as kilomasers ($L_{\rm H_2O}<10\,L_\odot$) or megamasers ($L_{\rm H_2O}>10\,L_\odot$) based on their 22 GHz line luminosities \citep[e.g.][]{kuo18}. Kilomasers are generally associated with star-forming regions, whereas megamasers are frequently associated with AGNs \citep{Lo2005}. Because H$_2$O masers in these environments arise under different physical conditions and may exhibit distinct spectral and spatial characteristics, these properties provide useful guidance for identifying possible maser contributions to the 380 GHz emission.

AGN-associated masers can arise from circumnuclear disks (disk masers; \citealt{kuo11, gao16}) or molecular clouds interacting with AGN jets (jet masers; \citealt{Claussen1998,Peck2003}). Disk masers often exhibit triple-peaked spectra consisting of redshifted, systemic, and blueshifted complexes \citep[e.g.][]{kuo11}. Individual maser features in disk masers typically have linewidths of only a few km~s$^{-1}$, whereas blended features can produce broader components with linewidths of a few tens of km~s$^{-1}$. Jet masers, in contrast, may exhibit relatively smooth, broad spectral features with linewidths of $\sim100$ km~s$^{-1}$ and substantial velocity offsets from the systemic velocity. These spectral characteristics may therefore provide useful clues as to whether the observed H$_2$O emission is associated with AGN activity.

While AGN-associated masers often exhibit spectral characteristics that differ from those of thermal molecular lines, distinguishing star-formation-associated masers from thermal emission can be more challenging. This is because the combined emission from numerous unresolved masing regions associated with star formation can produce broad, smooth spectral profiles resembling those of thermal molecular tracers \citep[e.g.][]{Konig2017}. Thus, a thermal-like spectral profile does not necessarily exclude maser amplification in an H$_2$O transition capable of masing. Distinguishing such emission from thermal H$_2$O may therefore require line-ratio analysis and multi-transition excitation modeling \citep{Konig2017}.

The spatial distribution of H$_2$O emission provides another important diagnostic. AGN-associated masers typically arise from regions much more compact than the extended dust-emitting regions responsible for most of the infrared emission in our sample, and their locations may be offset from the peak of the dust continuum. In strongly lensed galaxies, even a small source-plane displacement between a compact masing region and the more extended dust emission can produce substantial differences in their observed image-plane positions and morphologies owing to differential lensing. Conversely, if the 380 GHz H$_2$O emission is predominantly thermal and originates from the same regions as the warm dust and other thermal molecular tracers \citep[e.g., see Figures A.1 and A.2 in][]{yang2016}, their observed morphologies and centroid positions would generally be expected to resemble one another. Significant differences between H$_2$O and dust or other thermal molecular tracers may therefore indicate a distinct emission origin, potentially involving maser amplification. However, such differences alone are not conclusive, since thermal H$_2$O emission may also trace gas with different physical conditions or spatial distributions. We therefore assess possible maser contributions by jointly examining the spectral and spatial characteristics of the 380 GHz H$_2$O emission relative to available thermal tracers.

\section{Results}\label{sec:results}

Our ALMA survey resulted in robust detections of the 380 GHz H$_2$O
line in nine of the 12 high-redshift HyLIRGs in our sample, with a
tentative detection in one additional source and nondetections in the remaining two (see Table~\ref{tab:observing_parameters}), corresponding to an
overall detection rate of 83\% when the tentative case is included.
Several sources exhibit spectral and morphological properties that 
may not be fully explained by thermal emission. Before exploring the nature of the detected H$_{2}$O emission in detail, we first examine the continuum emission, which primarily traces thermal dust and therefore provides an important reference for comparison with the spatial distribution of the 380 GHz H$_{2}$O emission.

\subsection{Continuum Emissions}
\begin{figure*}
\begin{center} 
\vspace*{0.5 cm} 
\hspace*{-0.3 cm} 
\includegraphics[trim = 10 10 0 0, clip, scale=0.75]{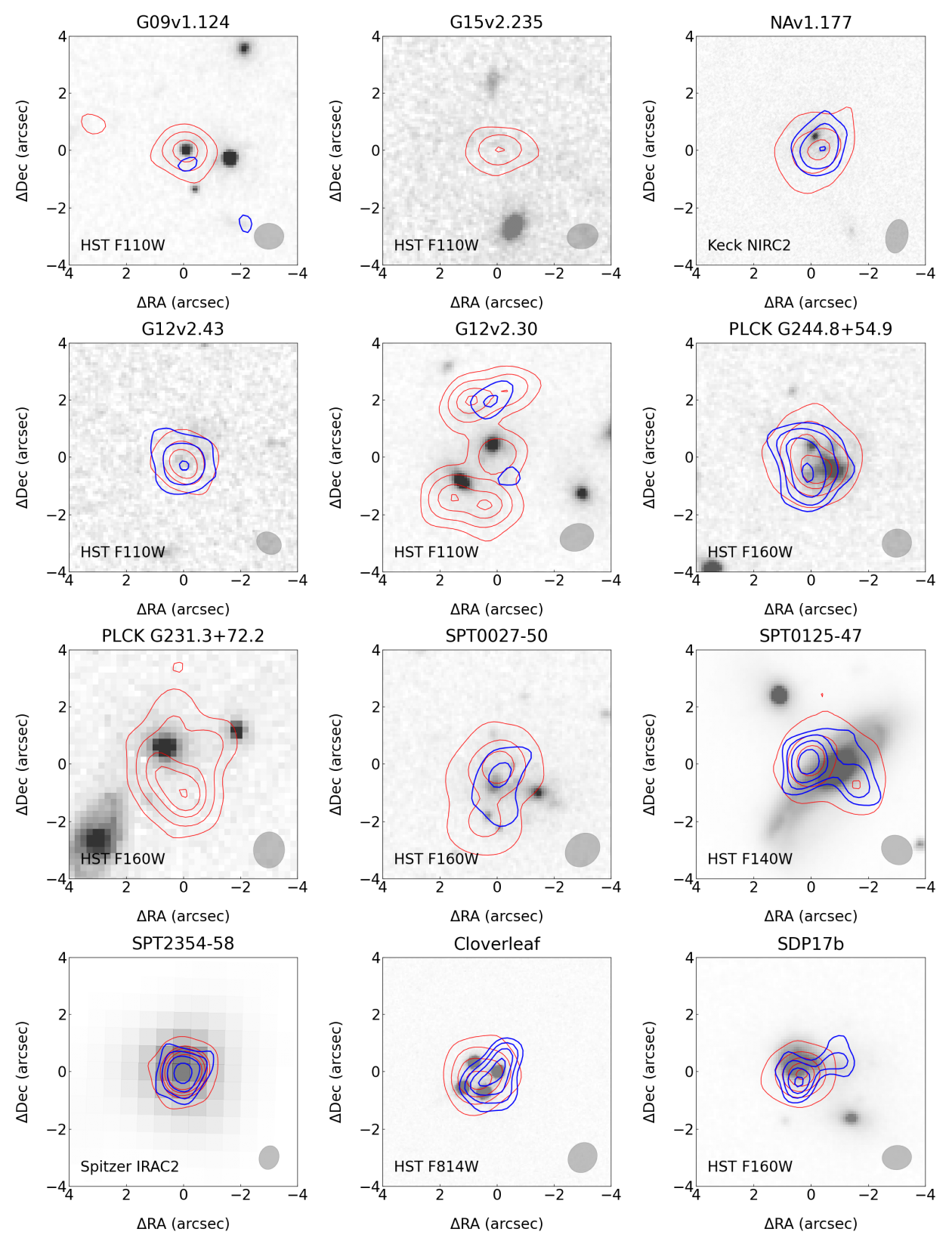}
\vspace*{0 cm} 
\caption{ALMA continuum (red contours) and 380 GHz H$_2$O line emission (blue contours) overlaid on the best available optical or near-infrared images of the sample. The telescope/instrument and filter used for each background image are indicated in the lower left corner. Except for the Cloverleaf and SDP17b, both continuum and H$_2$O contours start at $3\sigma$ and increase by factors of $\sqrt{2}$, where $\sigma$ is the rms noise of the corresponding image. For the Cloverleaf (SDP17b), the continuum and H$_2$O contours start at $3\sigma$ and increase in steps of $4\sigma$ ($8\sigma$) and $1\sigma$, respectively. The FWHM of the ALMA synthesized beam for the continuum image is shown as an ellipse in the lower right corner of each panel. Except for G12v2.30, the lensed emission is only mildly resolved at the $\sim1\arcsec$ angular resolution of our ALMA observations. }
\label{fig:continuum_map_all_sources}
\end{center} 
\end{figure*}

Figure~\ref{fig:continuum_map_all_sources} presents the continuum emission of the 12 HyLIRGs in our sample. The red contours show detected continuum emission overlaid on the best available optical or near-infrared images of the sources. The optical/near-infrared images primarily reveal the foreground lensing galaxies, although lensed emission from the background galaxies is also visible in some systems, such as Cloverleaf.

Because the Einstein radii of most of the lensing systems in our sample
are $\lesssim1\arcsec$, the individual lensed images are not fully resolved
at the angular resolution of our ALMA observations ($\sim1\arcsec$).
Nevertheless, extended or multiple continuum components are clearly
visible or mildly resolved in several sources, including G12v2.30, SPT0027$-$50, and
SPT0125$-$47. To explore whether the continuum emission primarily originates from thermal dust, we examined the spectral properties of the continuum emission
using the flux densities measured in the four spectral windows.
Table~\ref{tab:flux_measurement} summarizes the measured continuum flux densities and the spectral
indices ($\alpha$) obtained by fitting power-law models of the form
$S_\nu\propto\nu^\alpha$. The continuum flux density generally increases
with frequency, with most sources exhibiting spectral indices of
$\alpha\sim4$. 

In the optically thin Rayleigh--Jeans limit, the spectral
index is related to the dust emissivity index by $\alpha\simeq2+\beta$
\citep[e.g.][]{yang2023}, such that $\alpha\sim4$ corresponds approximately
to $\beta\sim2$. The continuum emission in most of our sources is therefore
consistent with being dominated by thermal dust
\citep[e.g., $\beta\sim2.2\pm0.6$; see][]{bendo2025}. The Cloverleaf,
a well-known strongly lensed broad-absorption-line quasar, exhibits the
flattest continuum spectrum in the sample, with $\alpha=1.04\pm1.31$,
corresponding nominally to $\beta=-0.96\pm1.31$. Since such a low value
of $\beta$ is physically implausible for optically thin dust emission
\citep{bendo2025}, the flat continuum slope of the Cloverleaf may indicate
a significant AGN-related contribution in addition to thermal dust
emission.

Finally, we note that G09v1.124 is a binary HyLIRG system consisting of
two distinct components separated by $\sim10\arcsec$ in the dust
continuum image \citep{Ivison2013,yang2013}. The eastern component,
G09v1.124-W, is an unlensed HyLIRG hosting a powerful AGN
\citep{yang2013}, whereas the western component, G09v1.124-T, is weakly
lensed with a magnification factor of $\mu=1.5\pm0.2$. Because the two
components are distinct galaxies and no 380 GHz H$_2$O emission is
detected toward G09v1.124-T, we focus only on G09v1.124-W in the
following analysis. Hereafter, ``G09v1.124'' refers specifically to
G09v1.124-W.

\subsection{Morphology of the 380 GHz H$_{2}$O Emission}\label{sec:morphology_comparison}

To investigate whether the detected 380 GHz H$_2$O emission traces the thermal emission in our target galaxies, we compare its spatial distribution with that of the dust continuum. Figure~\ref{fig:continuum_map_all_sources} presents the moment-zero (MOM0) maps of the 380 GHz H$_2$O line overlaid on the dust continuum emission. The blue contours show the integrated H$_2$O emission above the $3\sigma$ level. The 380 GHz line is detected toward all sources except G15v2.235 and PLCK G231.3+72.2, while only a tentative detection is obtained toward G09v1.124. 

The sources with robust 380 GHz H$_2$O detections can be broadly divided into two categories. The first comprises NAv1.177, G12v2.43, SPT0125$-$47, and SPT2354$-$58, for which the H$_2$O emission and dust continuum exhibit broadly consistent morphologies and peak positions at the angular resolution of our observations. Their similar image-plane distributions suggest that the two emission components arise from broadly similar regions in the source plane. 


The second category comprises G12v2.30, PLCK G244.8+54.9, SPT0027$-$50, the Cloverleaf, and SDP17b. In these five sources, the peak positions of the 380 GHz H$_2$O emission are significantly offset from those of the dust continuum, and most also exhibit substantially different morphologies, with the most pronounced discrepancy in Cloverleaf. These differences indicate that the H$_{2}$O and dust continuum emission do not share identical intrinsic spatial distributions. We therefore performed gravitational lens modeling (Appendix~A) to investigate their source-plane properties. The modeling results reveal that, in most of these systems, the 380 GHz H$_{2}$O emission arises from compact regions that are significantly displaced from the peak of the more extended dust continuum emission. The implications of the compact and spatially offset H$_{2}$O emission for the origin of the 380 GHz line are discussed in Section~\ref{sec:discussion}.

\begin{figure*}
\begin{center} 
\vspace*{0.0 cm} 
\hspace*{-0.3 cm} 
\includegraphics[trim = 0 10 0 0, clip, scale=0.73]{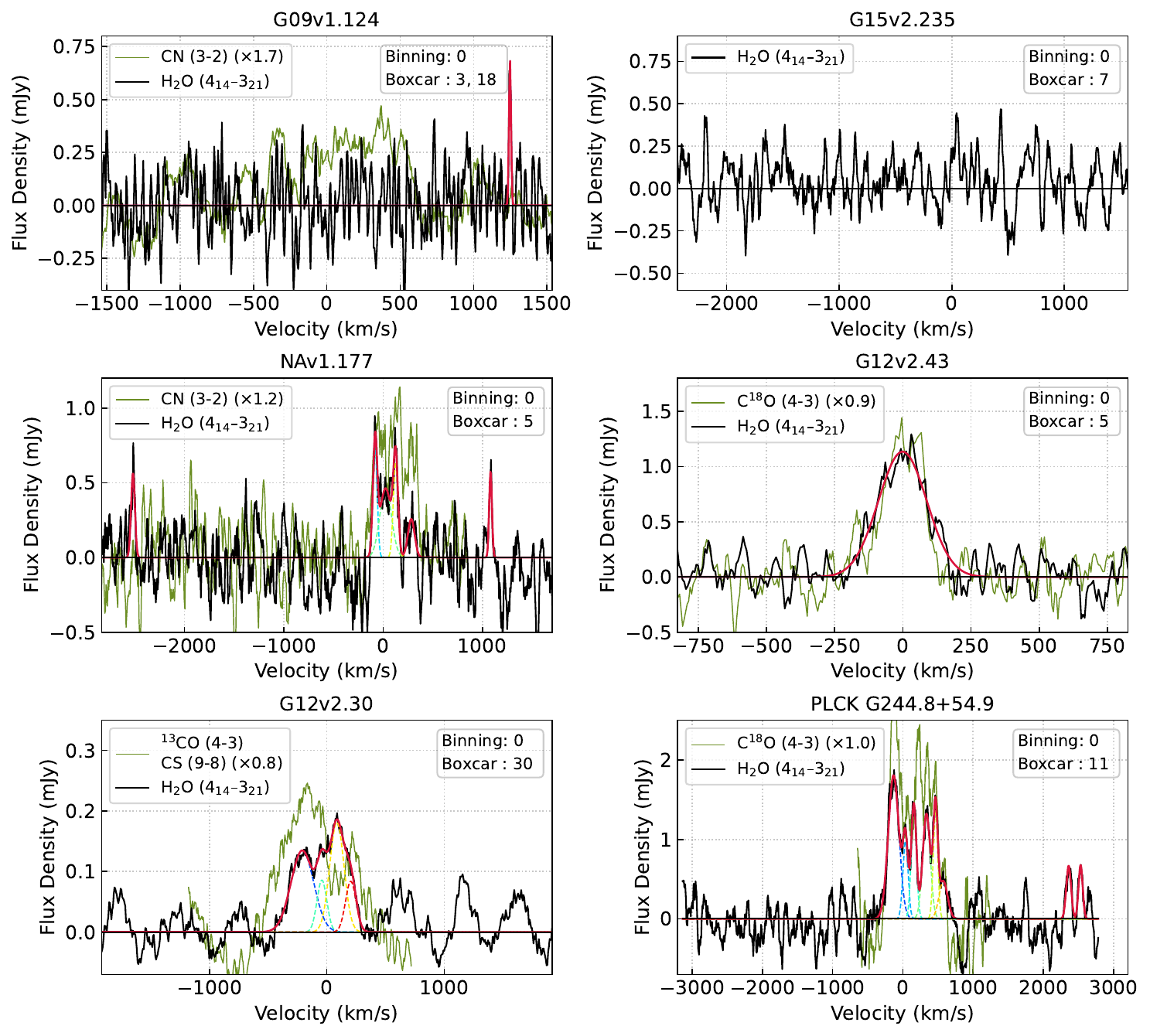}
\vspace*{0 cm} 
\caption{Spectra of the 380 GHz H$_2$O line for the first six sources listed in Table~1 (black lines). The horizontal axis shows velocity relative to the
systemic velocity of each source, and the vertical axis shows the
flux density in mJy. To characterize the line widths of individual
spectral features, particularly the narrow components, we performed
Gaussian decomposition of the H$_2$O spectra. The individual Gaussian
components are shown as dashed lines in different colors (red, yellow,
green, and cyan), sorted according to their central velocities.
The red solid line shows the sum of all Gaussian components included
in the fit. The green solid line in each
panel shows the spectrum of a representative thermal molecular line
for comparison with the 380 GHz H$_2$O line profile. The smoothing kernel size adopted for each spectrum is indicated in the upper-right corner of each panel. For G09v1.124, different smoothing
kernel sizes were adopted for the H$_2$O and CN(3$-$2) spectra
(3 and 18, respectively) to better reveal their spectral features. The For G12v2.30, the $^{13}{\rm CO}(4-3)$ and CS($9-8)$ lines are highly blended, and the green solid line therefore represents their combined emission profile. }
\label{fig:spectra1}
\end{center} 
\end{figure*} 

\begin{figure*}
\begin{center} 
\vspace*{0.0 cm} 
\hspace*{-0.3 cm} 
\includegraphics[trim = 0 10 0 0, clip, scale=0.73]{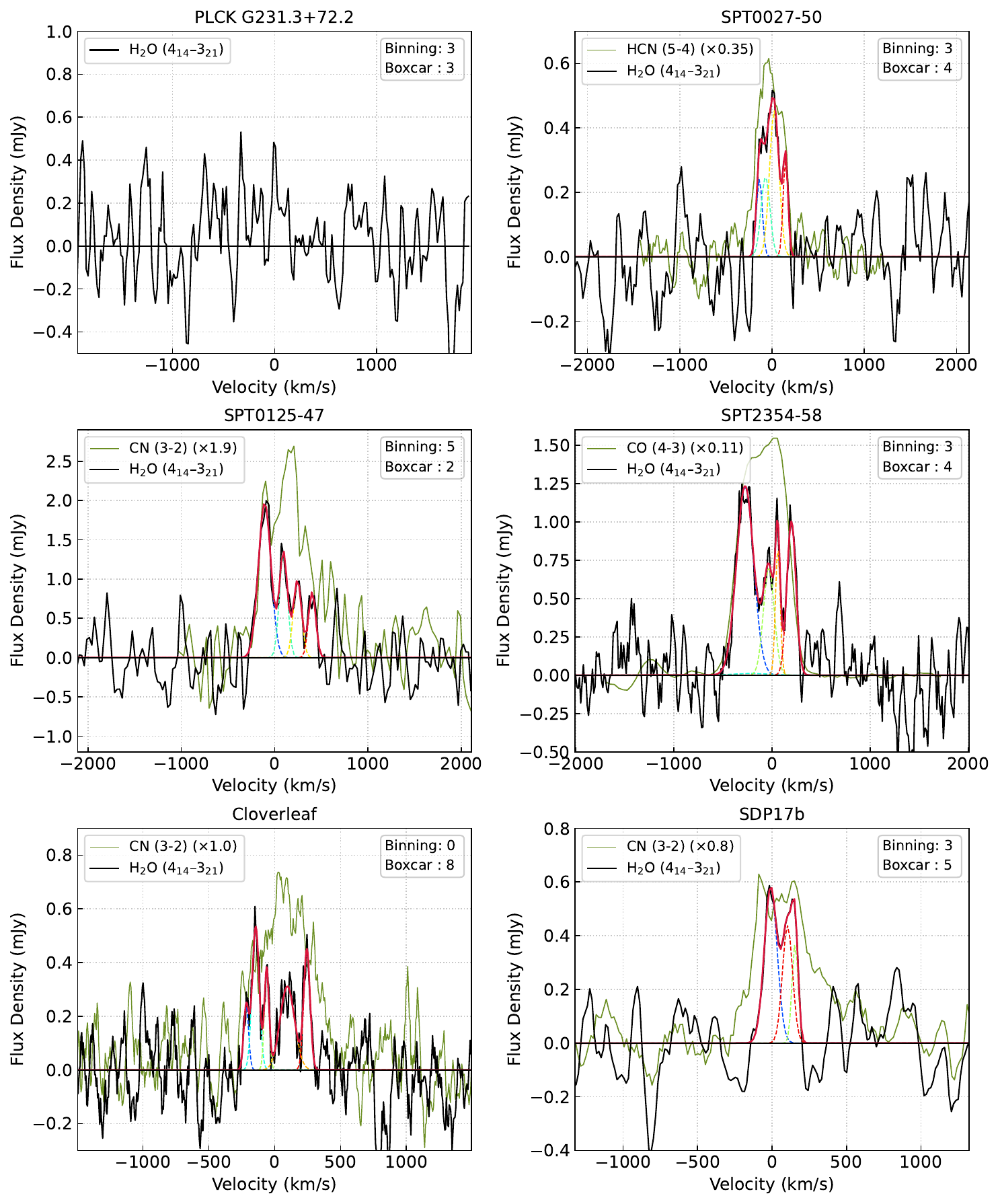}
\vspace*{0 cm} 
\caption{Same as Figure~\ref{fig:spectra1}, but for the remaining six sources listed in Table~1. }
\label{fig:spectra2}
\end{center} 
\end{figure*}

\subsection{The Spectra of the 380 GHz Line}

In addition to the morphological comparison, we examine the spectral characteristics of the 380 GHz H$_2$O emission for evidence of a possible maser origin. 

Figures~\ref{fig:spectra1} and \ref{fig:spectra2} present the spectrally
smoothed 380 GHz H$_2$O line profiles of our sample. The black curves show the
emission extracted from the spectral window containing the redshifted
380 GHz line, while the green curves show thermal molecular lines of
comparable strength identified from our ALMA data for comparison (see Section~\ref{sec:line_profile_comparison} for details). 
To characterize the overall linewidths and narrower spectral features, we decomposed the
H$_2$O spectra into Gaussian components. The individual best-fitting
components and their sum are shown in the spectra. We emphasize that this
decomposition is used to characterize the spectral profiles and does not
necessarily imply that each Gaussian represents a physically distinct
component.


\begin{figure*}
    \centering
    \hspace{-1.2cm}
    \includegraphics[width=0.42\linewidth]{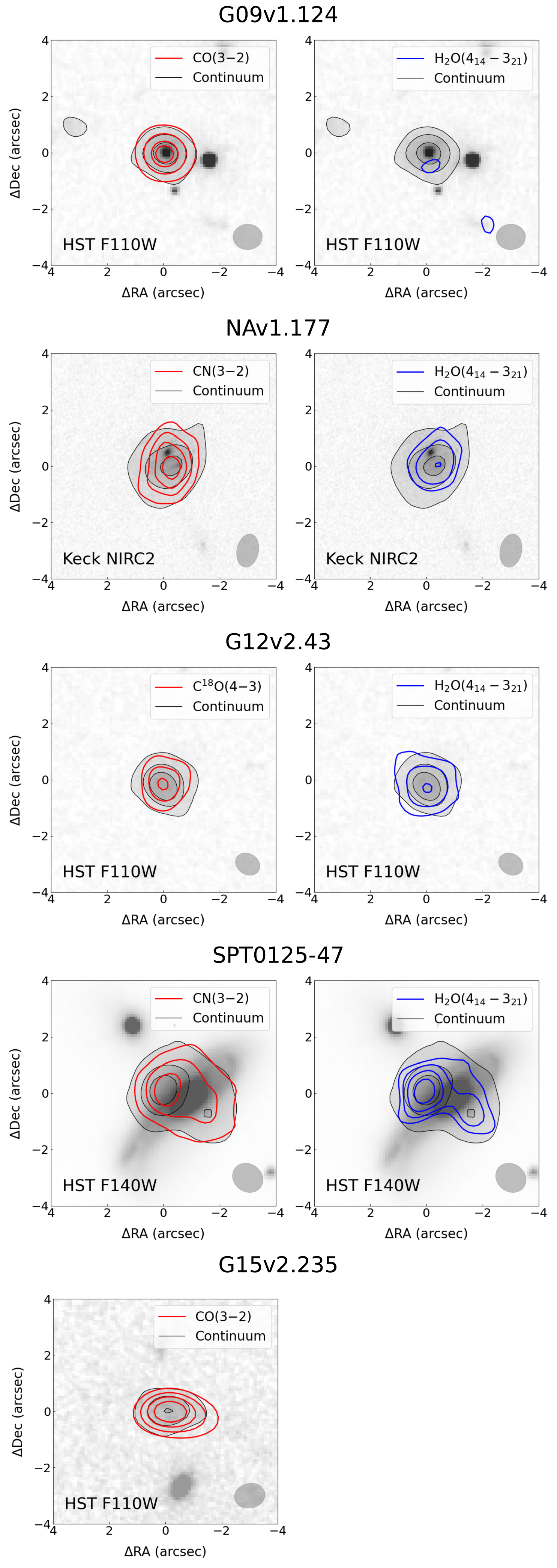}
    \hspace{0.03\linewidth}
\includegraphics[width=0.42\linewidth]{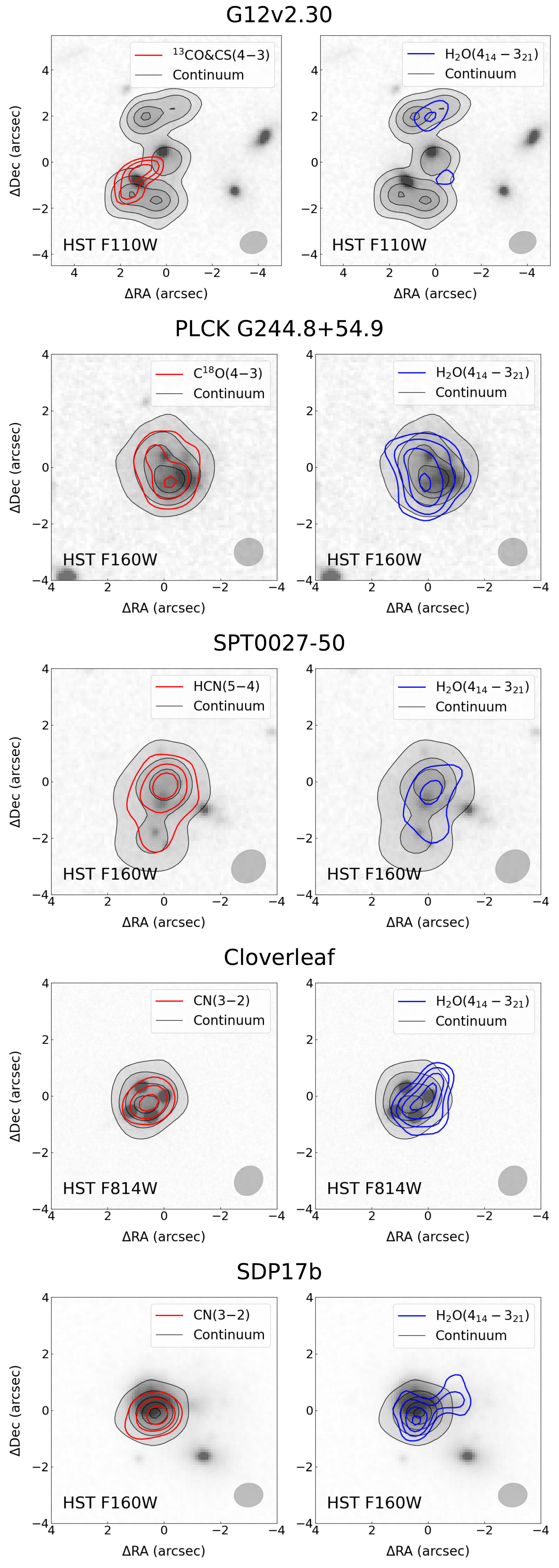}
    \caption{Comparison of the spatial distributions of the 380 GHz H$_2$O line,
thermal molecular line emission, and dust continuum. For each source,
the two adjacent panels show the thermal molecular line emission
(left; yellow and magenta contours) and the 380 GHz H$_2$O emission
(right; blue contours), overlaid on the dust continuum image
(grayscale). Sources in the left column are those for which the
morphology and position of the 380 GHz H$_2$O emission are broadly
consistent with those of the dust continuum and thermal molecular
line emission. Sources in the right column exhibit significant
differences in the morphology and/or peak position of the 380 GHz
H$_2$O emission relative to the thermal tracers. The contours follow
the same convention as in Figure~\ref{fig:continuum_map_all_sources}. }
    \label{fig:morphology_comparison}
\end{figure*}

Robust 380 GHz H$_2$O emission is detected toward nine sources, while
a tentative $\sim4\sigma$ narrow feature is detected toward G09v1.124
at $V\sim1250$ km~s$^{-1}$ relative to the systemic velocity. No significant emission is detected toward
G15v2.235 or PLCK G231.3$+$72.2. All nine robust detections contain
emission near the systemic velocity, with peak intensities of $\sim$0.5--2 mJy
beam$^{-1}$. Given the synthesized beams of $\sim$$1\arcsec$, these peak
intensities correspond to low beam-averaged brightness temperatures
($T_{\rm B}\sim0.02$--0.08 K), which do not provide direct evidence for
maser amplification. However, these low values do not rule out maser
emission, as the intrinsic brightness temperatures could be
substantially higher if the emitting regions are intrinsically compact. 

Interestingly, rather than displaying
only the smooth, broad profiles commonly observed for thermal
submillimeter H$_2$O lines in high-redshift galaxies
\citep[e.g.][]{Omont2011,yang2016}, seven of the nine robust detections
(78\%) exhibit more complex profiles containing narrower features. In
particular, our spectral decomposition indicates that five sources---NAv1.177, SPT0027$-$50, SPT0125$-$47,
the Cloverleaf, and SDP17b---are dominated by relatively narrow spectral
components with FWHM $\sim50$--100 km~s$^{-1}$. Three of these sources---SPT0027$-$50, the Cloverleaf, and SDP17b---also show H$_2$O emission spatially displaced from the dust continuum, as discussed in Section~\ref{sec:morphology_comparison}.  In the remaining four
detections, the fitted spectral components typically have FWHM linewidths
of $\sim100$--200 km~s$^{-1}$. Although noise may introduce spurious
narrow features or enhance genuine spectral variations within an
underlying broad line profile, the profiles observed in several sources
do not simply resemble smooth, broad Gaussian profiles modified by randomly distributed noise
spikes. Rather, they exhibit pronounced spectral substructure around the
systemic velocity.

If real, these narrower features could indicate a contribution from
380 GHz H$_2$O maser emission. We note, however, that although thermal submillimeter H$_2$O lines are commonly observed to have spectral profiles similar to those of other thermal molecular tracers \citep[e.g.][]{yang2016}, differences between the 380 GHz H$_2$O profiles and those of other molecular lines do not uniquely indicate maser emission. This is because the abundance and excitation of H$_2$O are particularly sensitive to the local physical conditions, and some thermal H$_2$O transitions may therefore trace somewhat different gas from species such as CO. Therefore, a more direct test would be to compare the 380 GHz H$_2$O line profiles with
those of other thermal H$_2$O transitions in the same sources. Such a comparison would help establish whether the 380 GHz line exhibits unusual spectral characteristics relative to other H$_2$O transitions. This systematic comparison is beyond the scope of the present paper and will be explored in subsequent work, together with a detailed analysis of the other molecular lines detected in our ALMA survey.


\textbf{Candidate high-velocity features.---}
In addition to the emission near the systemic velocities, we identify
candidate high-velocity features in NAv1.177 and PLCK G244.8$+$54.9.
Here, we use the term ``high velocity'' by analogy with nearby H$_2$O
disk megamasers, in which redshifted and blueshifted maser components
arise from the high-velocity portions of a nearly edge-on rotating disk
(e.g., NGC~4258; Argon et al. 2007). Such components commonly occur at
velocity offsets of several hundred to $\sim1000$ km~s$^{-1}$ from
systemic in nearby disk megamasers and may reach even larger offsets
(e.g., $>2000$ km~s$^{-1}$; Yang et al. 2023) around the most massive
SMBHs.

In NAv1.177, two narrow features with fitted FWHM linewidths of
$\sim10$ km~s$^{-1}$ are detected at approximately $-2500$ and
$+1080$ km~s$^{-1}$ relative to the systemic velocity, with peak
significances of $4.8\sigma$ and $4.5\sigma$, respectively. In
PLCK G244.8$+$54.9, an additional feature is tentatively detected at
$V\sim+2400$ km~s$^{-1}$, although at only $\sim2\sigma$ significance.
If confirmed, the combination of narrow linewidths and extreme velocity
offsets would make these features particularly interesting candidates
for high-velocity maser emission associated with rapidly rotating
circumnuclear gas.

If interpreted as emission from edge-on Keplerian disks, the observed
velocity offsets could potentially provide constraints on the SMBH
masses in these systems. However, given the modest detection
significances---and particularly the low significance of the feature in
PLCK G244.8$+$54.9---we regard all of these candidate high-velocity
features as tentative. Deeper observations are required to confirm their
reality and determine their physical origin.

\section{Discussion}\label{sec:discussion}
The results presented in Section~\ref{sec:results} motivate a more detailed examination of the origin of the detected 380 GHz H$_2$O emission. In this section, we compare its spectral and spatial properties with those of thermal molecular tracers, examine the intrinsic source sizes inferred from our lens modeling, and investigate the relation between the 380 GHz H$_2$O and infrared luminosities to assess the evidence for a maser origin.

\subsection{Comparison with Thermal Molecular Tracers}\label{sec:line_profile_comparison}

For each source, we selected a representative thermal molecular line identified in our ALMA observations with a flux density comparable to that of the 380 GHz H$_2$O line and overplotted the two spectra in Figures~\ref{fig:spectra1} and \ref{fig:spectra2}. This allows the line profiles to be compared at similar signal-to-noise ratios while avoiding overly crowded figures. In the following discussion, we focus on a qualitative comparison of the 380 GHz H$_2$O line with the representative thermal molecular lines to investigate the possible contribution from maser emission. A more comprehensive analysis and presentation of the detailed spectral properties of all molecular lines detected in our ALMA survey, including the 380 GHz H$_2$O line, will be provided in a subsequent paper.

Based on the spectral (Figures~\ref{fig:spectra1} and \ref{fig:spectra2}) and spatial (Figure~\ref{fig:morphology_comparison})
comparisons, the nine robust detections separate into two broad groups.
Two sources, G12v2.43 and SPT0125$-$47, show no significant differences
from the thermal molecular tracers in either their spectral profiles or
spatial distributions. The remaining seven sources exhibit significant
differences in their spectral properties, spatial distributions, or
both, as discussed below.

For G12v2.43 and SPT0125$-$47, the spatial distribution of the 380 GHz emission closely follows that of both the representative molecular line and the dust continuum (Figure~\ref{fig:morphology_comparison}). In addition, the 380 GHz spectrum of G12v2.43 is also broad and smooth, closely resembling that of the thermal molecular tracer. Finally, although the 380 GHz profile for SPT0125$-$47 appears somewhat more asymmetric than that of the comparison line, which could result from differential lensing \citep[e.g.][]{yang2016,yang2019}, it does not exhibit pronounced narrow spectral features beyond what would be expected from the noise. Taken together, the spectral and spatial comparisons provide no compelling evidence that the 380 GHz emission in these two sources differs from the thermal molecular tracers.

Among the remaining seven sources, two (NAv1.177 and SPT2354$-$58) exhibit significant discrepancies primarily in their spectral profiles. NAv1.177 is particularly interesting because its line profile near the systemic velocity shows two spectral features that are substantially narrower (FWHM $\sim50$ km~s$^{-1}$) than the representative thermal molecular line (see Figure~\ref{fig:spectra1}). In addition, it shows two candidate high-velocity components at a significance of $\sim4.5\sigma$. If confirmed, these components could be consistent with maser emission associated with a circumnuclear rotating disk around a supermassive black hole. SPT2354$-$58, on the other hand, exhibits prominent narrow spectral features that are absent in the comparison CO($4-3$) line. Although such features could arise from thermal H$_2$O emission tracing compact gas components with different velocities, amplification by maser emission provides another possible explanation.

Two additional sources (PLCK G244.8$+$54.9 and SPT0027$-$50) exhibit broadly similar spectral profiles but distinctly different spatial distributions from the thermal molecular tracers. Since different molecular species need not trace exactly the same gas, spatial differences alone cannot distinguish between thermal emission and compact maser emission. The physical origin of the 380 GHz emission in these systems is therefore further investigated through gravitational lens modeling discussed in Section~\ref{sec:lens_modeling}.

The remaining three sources, G12v2.30, the Cloverleaf, and SDP17b,
exhibit significant differences from the thermal tracers in {\it both} their
spectral profiles and spatial distributions. The presence of
discrepancies in two independent diagnostics makes it particularly
difficult to explain the 380 GHz emission as purely thermal.
These systems therefore provide especially strong motivation for the
lens-modeling analysis presented in Section~\ref{sec:lens_modeling}, where we investigate
the intrinsic locations and sizes of their 380 GHz emitting regions
and search for additional evidence of maser emission.


\setlength{\tabcolsep}{8pt}

\begin{deluxetable}{lcccccc}
    \tablewidth{0 pt}
    \tablecaption{Lens modeling results for the 380 GHz H$_{2}$O emission}
    \tablehead{
        \colhead{Source} & \colhead{$\Delta\alpha_{\rm s}$} &  \colhead{$\Delta\delta_{\rm s}$} & \colhead{$r_{\rm eff}$} & \colhead{$r_{\rm eff}$} & \colhead{$\mu_{\rm 380GHz}$}  &  \colhead{Lens Model} \\[-1.2ex]
        \colhead{} &  \colhead{(\arcsec)} &  \colhead{(\arcsec)} & \colhead{(\arcsec)} & \colhead{(pc)} &  \colhead{} & \colhead{Reference}  
    }
\startdata
\noalign{\vspace{3pt}}
G12v2.30         & $-0.616^{+0.025}_{-0.023}$ & $ -0.578^{+0.011}_{-0.009}$ & $0.11^{+0.02}_{-0.02}$      & $842^{+157}_{-157}$ & $8.1^{+1.7}_{-2.4}$ & B13\\
PLCK G244.8+54.9 & $0.045^{+0.004}_{-0.003}$ & $-0.224^{+0.001}_{-0.001}$ & $0.027^{+0.020}_{-0.005}$ &  $212^{+153}_{-42}$ &  $10.9^{+0.1}_{-0.1}$     &  K26\\
SPT0027-50 & $-0.333^{+0.004}_{-0.008}$ & $0.555^{+0.009}_{-0.008}$ & $0.011^{+0.002}_{-0.004}$ & $75^{+23}_{-23}$ & $4.9^{+0.6}_{-0.3}$ & S16\\
Cloverleaf & $-0.068^{+0.008}_{-0.011}$ & $-0.017^{+0.004}_{-0.007}$ & $0.026^{+0.001}_{-0.001}$ & $209^{+7}_{-7}$ & $13.7^{+1.1}_{-0.6}$ & Z23\\
\hline
SDP17b & $-0.046^{+0.031}_{-0.018}$ & $-0.178^{+0.029}_{-0.028}$ & $0.047^{+0.050}_{-0.025}$ & $389^{+416}_{-206}$ & $3.5^{+0.9}_{-0.7}$ & B13\\
       & $-0.993^{+ 0.010}_{- 0.005}$ & $0.439^{+0.039}_{-0.034}$ & $<0.30$ & $<2506$ &  &
\enddata

\tablecomments{
Column (1): Source name; 
Columns (2) \& (3): best-fit offsets in right ascension and declination,
respectively, of the H$_2$O emission relative to the position of the
primary lens; 
Columns (4) \& (5): best-fit effective radius of H$_{2}$O emission in units of arcseconds and pc, respectively; Column (6) : the magnification factor for the H$_{2}$O emission derived from our lens modeling with LENSTRONOMY; 
Column (7): the reference for the adopted lens mass model.}
Lens model reference --- (B13) \citet{bu13}; (K26) this work; (S16) \citet{spilker2016}; (Z23) \citet{zhang2023}.

\label{tab:intrinsic_size}
\end{deluxetable}
\setlength{\tabcolsep}{6pt}

\subsection{Intrinsic Sizes and Locations of the 380 GHz Emission}\label{sec:lens_modeling}

\begin{figure*}[t]
    \centering
    \includegraphics[width=0.7\textwidth,trim = 0 5 0 0,clip]{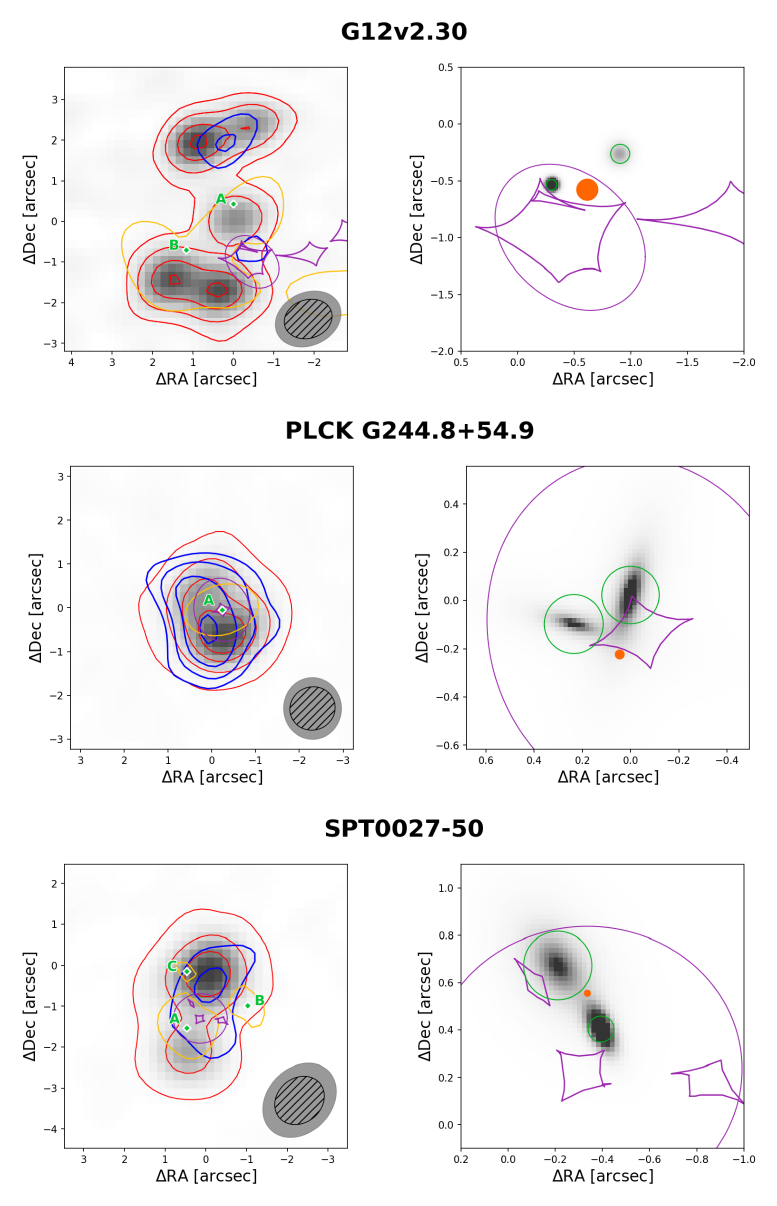}
    \caption{Image- and source-plane distributions of the continuum and 380 GHz
H$_2$O emission from our lens modeling of G12v2.30,
PLCK G244.8$+$54.9, and SPT0027$-$50. For each source, the left panel
shows the observed continuum emission (grayscale and red contours)
and 380 GHz H$_2$O emission (blue contours) in the image plane, with
contours following the same convention as in Figure~1. The right panel shows the reconstructed continuum emission (grayscale) and the modeled H$_2$O component(s) (salmon circles) in the source plane. The radii
of the salmon and green circles indicate the effective (half-light)
radii of the modeled H$_2$O and continuum emission, respectively. Since the formal uncertainties in the inferred H$_2$O source positions are comparable to or smaller than the radii of the salmon circles, positional error bars are omitted in the figure for clarity. For SPT0027$-$50, the plotted circle radius is enlarged by a factor of two for better visibility. For reference, the critical curves (yellow), caustics (purple),
lens positions (green diamonds), and synthesized beams of the continuum
(hatched ellipses) and H$_2$O (gray shaded ellipses) are shown in the figure.}
    \label{fig:lensing_model_3sources}
\end{figure*}

\begin{figure*}[t]
    \centering
    \includegraphics[width=0.7\textwidth,trim = 10 5 0 0,clip]{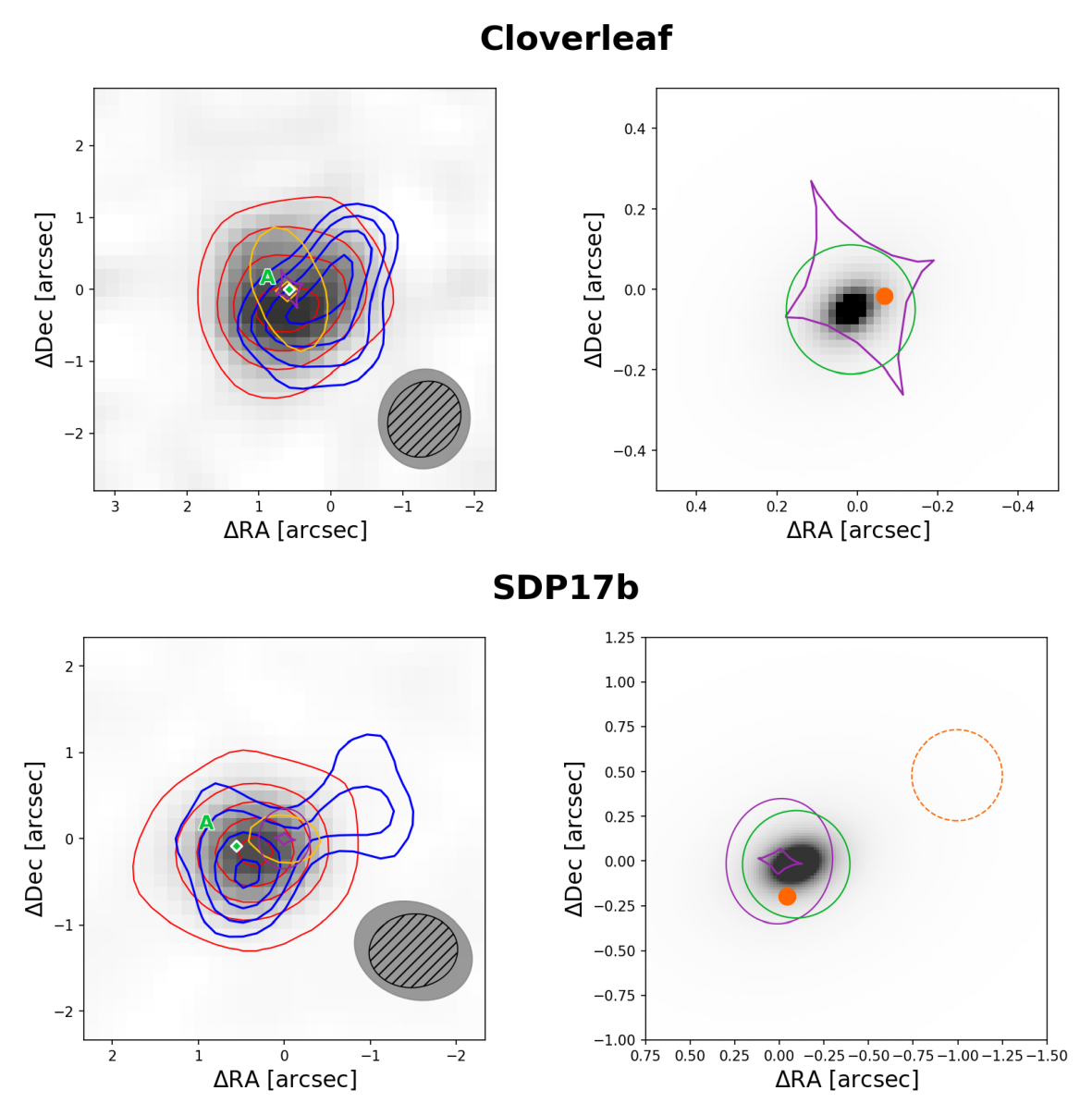}
    \caption{Same as Figure~5, but for the Cloverleaf and SDP17b. For the latter, the plotted radii of the filled salmon circles are enlarged by a factor of two for better visibility. For the northwestern H$_2$O component of SDP17b, the circle radius corresponds to the upper limit of $0\farcs28$ adopted for its source size in the lens modeling (see Appendix for details).}
    \label{fig:lensing_model_2sources}
\end{figure*}

The five sources that exhibit spatial distributions distinct from those
of the thermal molecular tracers (PLCK G244.8$+$54.9, SPT0027$-$50,
G12v2.30, the Cloverleaf, and SDP17b) suggest that the 380 GHz H$_2$O
emission traces gas components distinct from those responsible for the
thermal molecular and dust emission. To quantify the intrinsic sizes,
locations, and lensing magnifications of the 380 GHz emitting regions,
we performed gravitational lens modeling using the LENSTRONOMY software
package \citep{Birrer2018,Birrer2021}. The modeling procedure is described
in detail in Appendix~A, and the resulting source-plane reconstructions
are presented in Figures~\ref{fig:lensing_model_3sources} \& \ref{fig:lensing_model_2sources}.

With the exception of G12v2.30, the reconstructed 380 GHz emitting regions
are compact relative to the dust continuum, with characteristic physical
sizes ranging from $\sim$80 to $\sim$400 pc (Table~\ref{tab:intrinsic_size}). In
addition, the H$_2$O emission is significantly displaced from the dust
continuum in all four systems. The most striking example is SDP17b,
where the northwestern H$_2$O component is offset from the dust continuum
by approximately five continuum effective radii. Such compact and
spatially displaced emission is difficult to reconcile with thermal
H$_2$O emission associated with widespread star formation, which would
generally be expected to trace the dust continuum. Together with the
spectral differences discussed in Section~\ref{sec:line_profile_comparison}, these results provide
strong evidence for a maser contribution to the 380 GHz emission in
these four sources.

G12v2.30 exhibits somewhat different behavior. Although its reconstructed
380 GHz emitting region is more extended ($\sim850$ pc) than the dust
continuum, it is clearly displaced from both dust continuum clumps in
the source plane. This behavior contrasts with previous lens-modeling
studies of thermal submillimeter H$_2$O lines, which show that thermal
water emission closely follows the dust continuum in high-redshift
HyLIRGs \citep{yang2016}. The pronounced spatial offset therefore
suggests that the 380 GHz emission traces a physically distinct gas
component and provides additional evidence for a possible maser
contribution.

Although the compact sizes and spatial offsets suggest that the 380 GHz
emission does not simply trace the same thermal gas as the dust continuum
and other molecular tracers, it is important to note that these properties alone do not
unambiguously establish a maser origin. In particular, spatial offsets
may also arise from differences in the physical conditions, excitation,
or optical depths of the ISM components traced by the 380 GHz H$_2$O
transition and other thermal molecular lines. Nevertheless, previous
high-resolution observations of thermal H$_2$O emission in high-redshift
HyLIRGs have generally revealed spatial distributions consistent with
those of the dust continuum and other thermal molecular tracers
\citep[e.g.][]{yang2016}. In this context, the pronounced spatial
offsets and compact sizes found in our sample provide suggestive
evidence for a substantial maser contribution to the 380 GHz emission.
If maser amplification is indeed significant, it is reasonable to speculate that the 380 GHz emission may originate from AGN-associated masing gas in circumnuclear disks or regions interacting
with AGN-driven jets since such compact masing regions may exhibit image-plane distributions substantially different from those of the more extended thermal emission owing to differential lensing (see Section~\ref{sec:maser_diagnostics}). 



\begin{deluxetable}{lccccccc}
\tablewidth{0pt}
\tablecaption{Infrared luminosities, H$_2$O line measurements, and lensing magnifications.}

\tablehead{
\colhead{Source} &
\colhead{$L_{\rm IR}^{int}$} &
\colhead{$S_{\rm H_2O}$} &
\colhead{$\mu_{\rm Line}L_{\rm H_2O}$} &
\colhead{$\mu_{\rm Line}$} &
\colhead{peak SNR} &
\colhead{Ref. $L_{\rm IR}$} &
\colhead{Ref. Lens} \\[-1.2ex]
&
\colhead{($10^{12}\,L_\odot$)} &
\colhead{(Jy km s$^{-1}$)} &
\colhead{($10^{7}\,L_\odot$)} &
\colhead{} &
\colhead{} &
\colhead{} &
\colhead{} 
}

\startdata
G09v1.124 & $33.1\pm3.2$ & $0.012\pm0.002$ & $0.051\pm0.009$ & $6.9^{+0.6}_{-0.6}$ & 4.2 & I13 & C14 \\
G15v2.235 & $15.6\pm4.7$ & \nodata & \nodata & \nodata & \nodata & Y17 & \nodata \\
NAv1.177 & $10\pm2$ & $0.214\pm0.041$ & $1.18\pm0.22$ & 5.5 & 5.4 & Y16 & \nodata \\
G12v2.43 & $15.1\pm3.0$ & $0.253\pm0.011$ & $1.70\pm0.07$ & 5.5 & 24.5 & Y16 & \nodata \\
G12v2.30 & $16.4\pm4.4$ & $0.080\pm0.013$ & $0.572\pm0.095$ & $8.1^{+1.7}_{-2.4}$ & 3.8 & Y17 & This work \\
PLCK G244.8+54.9 & $12.2\pm0.4$ & $1.030\pm0.049$ & $6.48\pm0.31$ & $10.9^{+0.1}_{-0.1}$ & 4.8 & C18 & This work \\
PLCK G231.3+72.2 & $9.5\pm0.5$ & \nodata & \nodata & \nodata & \nodata & C18 & \nodata \\
SPT0027-50 & $21.5\pm3.4$ & $0.125\pm0.036$ & $0.986\pm0.280$ & $4.9^{+0.6}_{-0.3}$ & 3.8 & R20 & This work \\
SPT0125-47 & $32.9\pm5.4$ & $0.656\pm0.263$ & $3.06\pm1.23$ & $5.47^{+0.76}_{-0.76}$ & 5.0 & R20 & S16 \\
SPT2354-58 & $18.8\pm2.0$ & $0.538\pm0.110$ & $1.49\pm0.30$ & $6.29^{+0.36}_{-0.36}$ & 4.8 & \nodata & S16 \\
Cloverleaf & $8.9\pm1.9$ & $0.132\pm0.031$ & $0.636\pm0.147$ & $13.7^{+1.1}_{-0.6}$ & 4.9 & J19 & This work \\
SDP17b & $14.5\pm5.7$ & $0.118\pm0.026$ & $0.476\pm0.106$ & $3.5^{+0.9}_{-0.7}$  & 6.1 & Y17 & This work \\
\hline
MG J0414+0534 & $2.51\pm0.78$ & $1.000\pm0.100$ & $5.30\pm0.30$ & 34.8 & \nodata & S20 & I08 \\
APM 08279+5255 & $85\pm10$ & $0.690\pm0.060$ & $6.61\pm0.58$ & 4.0 & \nodata & Y23 & Y23 \\
NCv1.143 & $16\pm2$ & $0.240\pm0.060$ & $2.00\pm0.50$ & 9.0 & \nodata & Y23  & Y23 \\
\enddata

\tablecomments{
Column (1): Source name;
Column (2): intrinsic infrared luminosity integrated over
8--1000~$\micron$;
Column (3): integrated flux density of the 380 GHz H$_2$O line derived
from the Gaussian decomposition of the spectrum;
Column (4): apparent isotropic luminosity of the 380 GHz H$_2$O line;
Column (5): lensing magnification factor ($\mu_{\rm Line}$) adopted for
deriving the intrinsic 380 GHz H$_2$O line luminosity. For NAv1.177 and G12v2.43, no measured magnification factors are available; we therefore adopt $\mu_{\rm Line}=5.5$, the median magnification of the SPT lensed sources in \citet{spilker2016}, and use the same factor to estimate their intrinsic $L_{\rm IR}$ listed in Column (2);
Column (6): peak signal-to-noise ratio of the 380 GHz H$_2$O line;
Column (7): reference for the infrared luminosity;
Column (8): reference for the adopted lens model or magnification factor.
For G12v2.30, PLCK G244.8$+$54.9, SPT0027$-$50, Cloverleaf, and SDP17b,
$\mu_{\rm Line}$ is derived from the lens modeling presented in this work.\\
References~---~
(I13) \citet{Ivison2013};
(Y16) \citet{yang2016};
(Y17) \citet{yang2017};
(C18) \citet{Canameras2018};
(R20) \citet{reuter2020};
(J19) \citet{Jarugula19};
(S20) \citet{stacey2020};
(Y23) \citet{yang2023};
(C14) \citet{calanog2014};
(H12) \citet{Harris12};
(B13) \citet{bu13};
(B22) \citet{Berman22};
(S16) \citet{spilker2016};
(I08) \citet{impellizzeri08}.
}

\label{tab:IR_luminosity}
\end{deluxetable}

\subsection{Deviation from the Thermal H$_2$O–Infrared Luminosity Relation}

To further assess the physical origin of the 380 GHz emission, it is
instructive to examine the relation between the 380 GHz line luminosity
($L_{\rm H_2O}$) and the total infrared luminosity ($L_{\rm IR}$).
As first demonstrated by \citet{yang2013}, thermal submillimeter H$_2$O
lines exhibit remarkably tight correlations with $L_{\rm IR}$ over
nearly four orders of magnitude in infrared luminosity, with slopes
close to unity. These correlations are thought to arise primarily from
far-infrared (FIR) radiative pumping in regions containing warm dust
\citep[i.e., $T_{\rm d}\sim40$--90 K; see][]{Gonzalez2014}, suggesting that IR pumping
closely couples the thermal H$_2$O emission to the FIR radiation field
associated with nuclear star-forming regions in infrared galaxies \citep{yang2016,yang2017}. If the 380 GHz transition is likewise dominated by thermal emission, it may be expected to follow a similarly
tight relation. Significant deviations from this behavior could instead
indicate that additional physical processes contribute to the observed
380 GHz emission.

To construct the $L_{\rm H_2O}$--$L_{\rm IR}$ relation for the 380 GHz transition, we combine our sample with the three previously reported high-z 380 GHz detections in MG J0414$+$0534, APM 08279$+$5255, and NCv1.143 \citep{kuo2019,stacey2020,yang2023}. For the five sources whose 380 GHz emission is spatially distinct from the dust continuum, we derived the lensing magnifications using the source-plane models described in Appendix~A and used them to determine the intrinsic 380 GHz line luminosities. The resulting magnifications, intrinsic 380 GHz luminosities, and infrared luminosities are summarized in Table~\ref{tab:IR_luminosity}.

\begin{figure*}
\begin{center} 
\vspace*{0.5 cm} 
\hspace*{-0.3 cm} 
\includegraphics[trim = 30 10 0 0, scale=0.7]{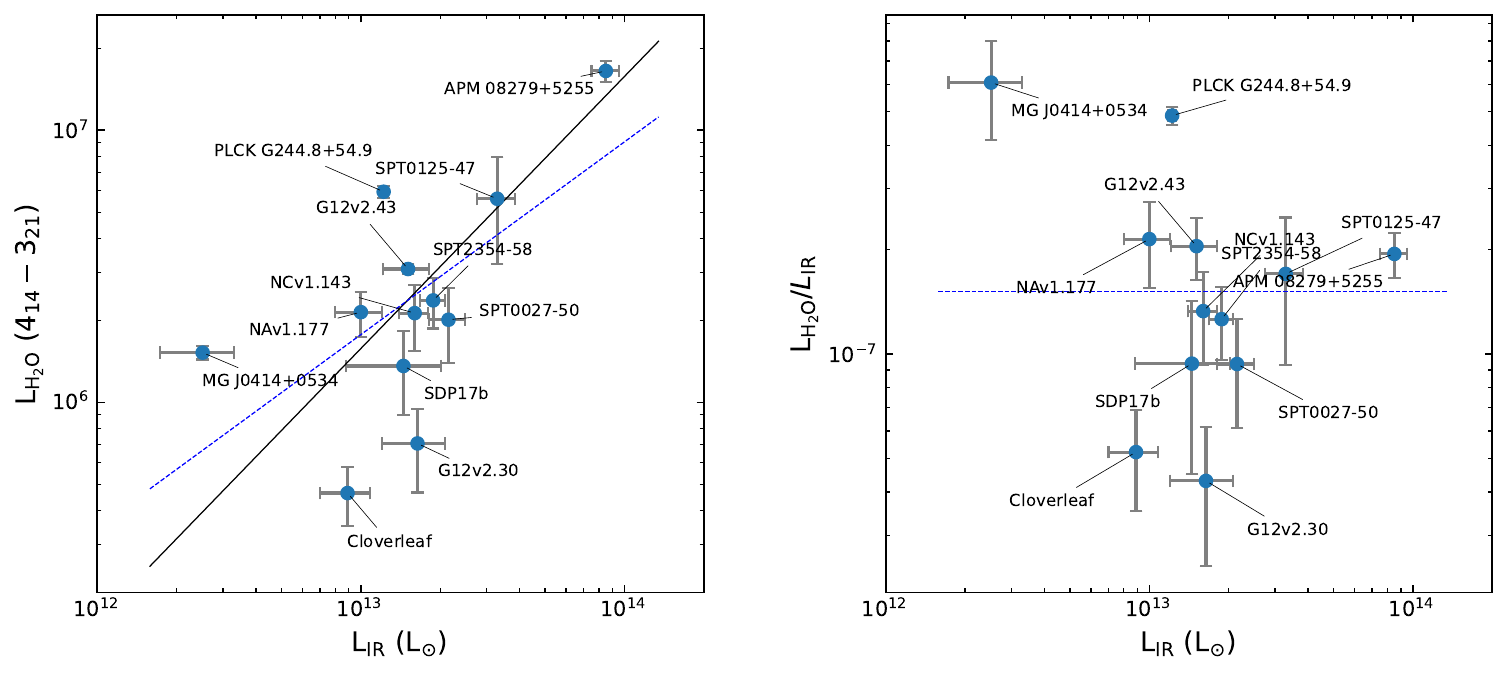}
\vspace*{0 cm} 
\caption{Left: $L_{\rm H_2O}$--$L_{\rm IR}$ relation for the 380 GHz H$_2$O
line. The filled blue circles represent high-redshift lensed systems
with detections of the 380 GHz H$_2$O line. The black line shows the
best-fit relation of the form
$L_{\rm H_2O}\propto L_{\rm IR}^{\alpha}$ with the slope fixed at
$\alpha=1$. The blue dashed line shows the best-fit relation when
$\alpha$ is allowed to vary.
Right: $L_{\rm H_2O}/L_{\rm IR}$ as a function of $L_{\rm IR}$.
The blue dashed line indicates the mean $L_{\rm H_2O}/L_{\rm IR}$
ratio for the 380 GHz H$_2$O line.}
\label{fig:IR-H2O-relation}
\end{center} 
\end{figure*}

The left panel of Figure~\ref{fig:IR-H2O-relation} presents the resulting $L_{\rm H_2O}$--$L_{\rm IR}$ relation. Although the 380 GHz luminosity clearly increases with infrared luminosity, the correlation exhibits substantially larger scatter than that observed for thermal submillimeter H$_2$O transitions. Following \citet{yang2013}, we parameterize the relation as

\begin{equation}
{\rm log}L_{\rm H_2O}=\alpha\,{\rm log}L_{\rm IR}+\beta,
\end{equation}

and determine the best-fitting parameters using a Bayesian Markov chain Monte Carlo (MCMC) analysis that explicitly includes an intrinsic scatter term. For comparison, we perform the same analysis for the eight thermal submillimeter H$_2$O transitions compiled by \citet{yang2013}. The best-fitting parameters are summarized in Table~\ref{tab:water-IR-relation}. Note that because thermal H$_2$O measurements are unavailable for most of the sources in our sample, we do not construct separate thermal $L_{\rm H_2O}$--$L_{\rm IR}$ relations for these sources. Instead, we adopt the thermal
$L_{\rm H_2O}$--$L_{\rm IR}$ derived from the sample compiled by \citet{yang2013}
as the basis for comparison.

\begin{figure}
\begin{center} 
\vspace*{0.0 cm} 
\hspace*{0.2 cm} 
\includegraphics[trim = 30 10 0 0, scale=0.53]{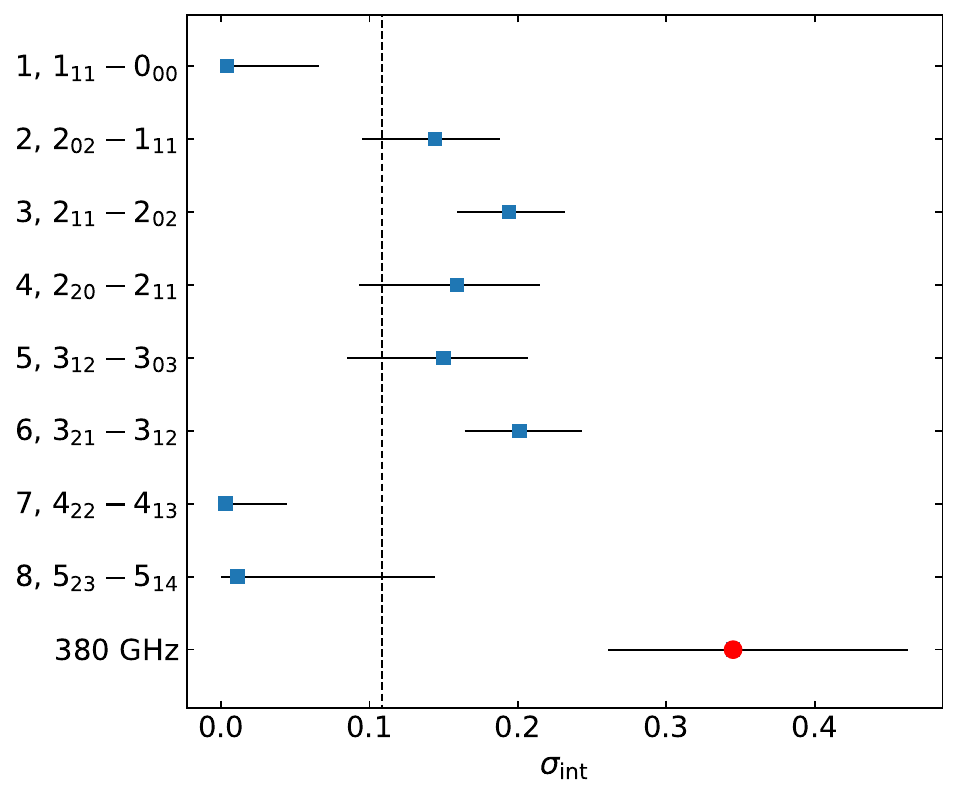}
\vspace*{0 cm} 
\caption{Intrinsic scatter ($\sigma_{\rm int}$) of the
$L_{\rm H_2O}$--$L_{\rm IR}$ relations for the submillimeter H$_2$O
lines explored in this work. The filled blue squares show
$\sigma_{\rm int}$ for the eight thermal H$_2$O lines investigated
by \citet{yang2013}, while the filled red circle indicates
$\sigma_{\rm int}$ for the 380 GHz H$_2$O line. }
\label{fig:intrinsic_scatter}
\end{center} 
\end{figure}

The most notable difference between the 380 GHz relation and those of
the thermal H$_2$O transitions is its substantially larger intrinsic
scatter. The intrinsic scatter of the 380 GHz relation is approximately
3.5 times larger than the average value measured for the eight thermal
submillimeter H$_2$O transitions
(Figure~\ref{fig:intrinsic_scatter}). The best-fitting relation also
shows some departure from the nearly linear scaling characteristic of
the thermal transitions. Together,
these results indicate that the 380 GHz line does not follow the same
tight luminosity scaling established for thermal submillimeter H$_2$O
emission.

An additional perspective is provided by the ratio $L_{\rm H_2O}/L_{\rm IR}$, shown in the right panel of Figure~\ref{fig:IR-H2O-relation}. As indicated by \citet{yang2013}, both nearby and high-redshift infrared galaxies exhibit remarkably similar values of $L_{\rm H_2O}/L_{\rm IR}$ for thermal submillimeter H$_2$O transitions, which may result from the tight coupling between 
the thermal H$_2$O emission and the FIR radiation field associated with star formation. Although the ratio exhibits intrinsic scatter, the sources are distributed over a relatively limited range ($\sim0.3$ dex) around $\sim9\times10^{-6}$  (see Table~\ref{tab:water-IR-relation}), without obvious outliers. In contrast, the 380 GHz detections have an average ratio of only $\sim1\times10^{-7}$, more than an order of magnitude lower than that of the thermal transitions. Furthermore, the 380 GHz detections exhibit significant scatter in this ratio, as seen in the right panel of Figure~\ref{fig:IR-H2O-relation}, suggesting a weaker coupling between the line emission and the FIR radiation field than for thermal H$_2$O transitions. Taken together, these characteristics indicate that the 380 GHz transition does not follow the luminosity scaling established for thermal submillimeter H$_2$O lines, suggesting that additional excitation processes may contribute to the observed 380 GHz emission.

\subsection{Possible Association with AGN Activity}

As discussed in Section 2.1, HyLIRGs are thought to have a high probability of hosting AGNs, including heavily obscured systems \citep{Ivison2019}. The possible presence of such AGNs in our sample is therefore relevant to interpreting the origin of the 380 GHz H$_2$O emission. However, existing observations generally provide limited constraints on the presence and luminosities of heavily obscured AGNs in our sample, with reliable constraints available for only a few sources. For example, \citet{Canameras2015} estimated that AGN heating contributes less than 10\% of the far-infrared luminosity in PLCK G244.8+54.9 and PLCK G231.3+72.2. Subsequent observations of dense molecular gas also revealed no clear evidence for significant AGN activity in these systems \citep{Canameras2021}.

We emphasize that even if most of our sample sources are similar to PLCK G244.8+54.9 and PLCK G231.3+72.2, with their infrared luminosities dominated by star formation, a relatively small AGN contribution to the total infrared luminosity does not necessarily rule out an AGN origin for the 380 GHz H$_2$O emission. To illustrate this possibility, we consider the accretion properties of nearby H$_2$O disk megamaser systems, which typically exhibit relatively low Eddington ratios ($\lambda_{\rm Edd}\sim0.01$; \citealt{kuo20}). If similar accretion conditions apply to high-redshift maser systems, a HyLIRG hosting a $10^9\,M_{\odot}$ black hole accreting at an Eddington ratio of 0.01 would have an AGN bolometric luminosity of approximately $3.3\times10^{11}\,L_{\odot}$. This corresponds to only $\sim3\%$ of the infrared luminosity of a typical HyLIRG with $L_{\rm IR}\sim10^{13}\,L_{\odot}$. Thus, even an AGN with a luminosity substantially lower than the galaxy's total infrared luminosity could provide physical conditions favorable for strong H$_2$O maser emission.

Consequently, the apparently star-formation-dominated infrared luminosities of our sample do not exclude the possibility that some of the detected 380 GHz H$_2$O emission is associated with AGN activity. Nevertheless, star-formation-associated maser emission remains a viable alternative explanation. Determining the relative importance of these mechanisms will require future multi-transition H$_2$O excitation analyses.

\setlength{\tabcolsep}{10pt}

\begin{deluxetable}{lccccc}
    \tablewidth{0 pt}
    \tablecaption{ The best-fit parameters of the $L_{\rm H_{2}O}-L_{\rm IR}$ correlation}
    \tablehead{
        \colhead{H$_2$O Line} & \colhead{$\nu_{\rm rest}$(GHz)} & \colhead{$\alpha$} & \colhead{$\beta$} & \colhead{$\sigma_{\rm int}$}
        & \colhead{$\langle L_{\rm H_2O}/L_{\rm IR}\rangle$} 
    }

\startdata
\noalign{\vspace{3pt}}
1, $1_{11}-0_{00}$
& 1113.343
& $0.863^{+0.109}_{-0.106}$
& $-3.891^{+1.189}_{-1.225}$
& $0.004^{+0.062}_{-0.003}$ 
& $3.29 \times 10^{-6}$\\[2pt]
2, $2_{02}-1_{11}$
& 987.927
& $1.064^{+0.043}_{-0.041}$
& $-5.875^{+0.490}_{-0.513}$
& $0.144^{+0.044}_{-0.049}$
& $7.58 \times 10^{-6}$\\[2pt]
3, $2_{11}-2_{02}$
& 752.033
& $1.099^{+0.048}_{-0.047}$
& $-6.488^{+0.553}_{-0.572}$
& $0.194^{+0.038}_{-0.035}$
& $5.53 \times 10^{-6}$\\[2pt]
4, $2_{20}-2_{11}$
& 1228.789
& $1.073^{+0.076}_{-0.074}$
& $-5.993^{+0.856}_{-0.882}$
& $0.159^{+0.056}_{-0.066}$
& $7.49 \times 10^{-6}$\\[2pt]
5, $3_{12}-3_{03}$
& 1097.365
& $1.007^{+0.067}_{-0.064}$
& $-5.226^{+0.739}_{-0.782}$
& $0.150^{+0.057}_{-0.065}$
& $7.10 \times 10^{-6}$\\[2pt]
6, $3_{21}-3_{12}$
& 1162.912
& $1.008^{+0.064}_{-0.063}$
& $-5.155^{+0.733}_{-0.751}$
& $0.201^{+0.042}_{-0.037}$
& $1.07 \times 10^{-5}$\\[2pt]
7, $4_{22}-4_{13}$
& 1207.639
& $0.988^{+0.069}_{-0.065}$
& $-5.067^{+0.773}_{-0.824}$
& $0.003^{+0.041}_{-0.003}$
& $5.71 \times 10^{-6}$\\[2pt]
8, $5_{23}-5_{14}$
& 1410.618
& $0.826^{+0.107}_{-0.103}$
& $-3.341^{+1.221}_{-1.265}$
& $0.011^{+0.133}_{-0.011}$
& $3.66 \times 10^{-6}$\\[2pt]
380 GHz
& 380.197
& $0.703^{+0.280}_{-0.302}$
& $-2.878^{+3.980}_{-3.698}$
& $0.345^{+0.118}_{-0.084}$
& $1.52 \times 10^{-7}$\\[2pt]
\enddata

\tablecomments{Column (1): H$_2$O transition; the first eight transitions are the
thermal submillimeter H$_2$O lines investigated by \citet{yang2013}
for their $L_{\rm H_2O}$--$L_{\rm IR}$ correlations, while the last
entry is the 380 GHz H$_2$O line studied in this work;
Column (2): rest frequency of the H$_2$O transition;
Columns (3) and (4): best-fit slope ($\alpha$) and intercept ($\beta$),
respectively, of the relation
$\log L_{\rm H_2O}=\alpha\log L_{\rm IR}+\beta$;
Column (5): intrinsic scatter of the $L_{\rm H_2O}$--$L_{\rm IR}$
relation;
Column (6): mean $L_{\rm H_2O}/L_{\rm IR}$ ratio for each transition. }

\label{tab:water-IR-relation}
\end{deluxetable}

\setlength{\tabcolsep}{6pt}

\section{Conclusion}

We have conducted the first systematic ALMA survey of 380 GHz H$_2$O emission in 12 strongly lensed HyLIRGs at $z\sim1.8$--3.5, with the goal of investigating the possible contribution from maser emission. Our survey reveals a remarkably high detection rate for the 380 GHz H$_2$O transition, with detections in 9 of the 12 galaxies in our sample. This result suggests that the 380 GHz transition is a strong and ubiquitous water line that can be detected at the $\sim1$ mJy level in strongly lensed high-redshift systems. 

To investigate whether the 380 GHz H$_2$O transition detected in high-redshift HyLIRGs can be explained solely by thermal emission or whether it contains a significant maser component, we have examined the current sample using three independent diagnostics, which are summarized as follows :

\begin{itemize}
  \item \textbf{Comparison with thermal molecular tracers ---} Seven of the nine robust detections exhibit significant differences from the thermal molecular lines in either their spectral profiles, spatial distributions, or both. Although such discrepancies could individually arise from different gas excitation conditions, they suggest that the 380 GHz transition is not simply tracing the same molecular gas responsible for the thermal emission.

  \item \textbf{Intrinsic source-plane distribution from gravitational lens modeling ---} In five of the detections, our lens modeling suggests that the reconstructed 380 GHz emitting regions are significantly displaced from the thermal dust emission, suggesting a physically distinct origin. For four of these five sources, the 380 GHz emissions in the source-plane are significantly more compact than the dust continuum emission. Such compact and offset emission is difficult to reconcile with thermal H$_2$O emission associated with widespread star formation. 
  
  \item \textbf{Deviations from the thermal $L_{\rm H_2O}$--$L_{\rm IR}$ relation ---} Unlike the thermal submillimeter H$_2$O transitions, which exhibit relatively tight correlations with infrared luminosity, the 380 GHz transition displays substantially larger intrinsic scatter and significant outliers. This behavior indicates that the luminosity of the 380 GHz line is not governed solely by the same physical mechanisms 
  behind the thermal water lines.

\end{itemize}

We emphasize that none of these diagnostics alone constitutes definitive proof of maser emission. Nevertheless, they collectively present a remarkably consistent picture that differs substantially from the expectations for thermal submillimeter H$_2$O emission. Taken together, only two sources (G12v2.43 and SPT0125$-$47) remain broadly consistent with a predominantly thermal origin. For the remaining seven robust detections, the consistency among these independent diagnostics strongly supports the interpretation that the detected 380 GHz emission likely includes a contribution of maser emission. Future observations with higher sensitivity and angular resolution will be crucial for confirming the maser nature of these sources, identifying their powering mechanisms, and ultimately assessing the feasibility of using 380 GHz disk masers for direct black hole mass measurements at cosmological distances.


%


\appendix
\twocolumngrid

\section{Gravitational Lens Modeling of Individual Sources}

As shown in Figures \ref{fig:continuum_map_all_sources} and \ref{fig:morphology_comparison}, five of the nine robust detections of the 380 GHz H$_2$O line in our survey—G12v2.30, PLCK G244.8$+$54.9, SPT0027$-$50, Cloverleaf, and SDP17b—exhibit spatial distributions that differ significantly from those of the dust continuum and thermal molecular tracers. These differences suggest that the 380 GHz emission originates from different locations in the source plane and may therefore experience different gravitational magnifications from the dust continuum. Consequently, the continuum magnification factors reported in the literature \citep[e.g.][]{bu13} cannot be directly applied to the 380 GHz emission. To determine the appropriate magnification factors and constrain the intrinsic sizes and source-plane locations of the 380 GHz emitting regions, we performed gravitational lens modeling of these five sources using the LENSTRONOMY package  \citep{Birrer2018,Birrer2021}. 

\subsection{The Lens Models}
Our lens modeling of the 380 GHz H$_2$O emission is based on image-plane
fitting. Rather than re-deriving the lens mass distributions by fitting
the high-resolution continuum visibilities \citep[e.g.][]{bu13}, we
adopt the lens models derived in previous studies and focus on
reconstructing the source-plane distribution of the comparatively faint
380 GHz H$_2$O emission, which is detected at only $\sim4$--$6\sigma$ in the integrated
intensity maps. At these signal-to-noise ratios (SNRs), image-plane
fitting of the moment-0 maps provides a more practical approach than
visibility-plane modeling \citep[e.g.][]{spilker2016} for reconstructing
the source-plane emission.

Before applying the published lens models to the 380 GHz emission, we first performed a reproducibility test to examine whether the published lens could be faithfully implemented within \texttt{LENSTRONOMY}. Specifically, we implemented the published lens and continuum source models \citep[e.g.][]{bu13,spilker2016} using the reported best-fit parameters and compared the resulting lensed images with those presented in the original studies. If the implementation reproduced the published image configuration, we considered the published lens model to be directly applicable to our analysis. Otherwise, the discrepancy could reflect intrinsic differences between \texttt{LENSTRONOMY} and the original modeling software, such as differences in parameter definitions, model implementations, or numerical conventions. In such cases, the published model parameters could not be directly adopted, and the lens model had to be re-derived within the \texttt{LENSTRONOMY} framework before modeling the 380 GHz emission.

For four of the five sources (G12v2.30, SPT0027$-$50, Cloverleaf, and SDP17b) that require lens modeling for the 380 GHz emission, \texttt{LENSTRONOMY} successfully reproduced the published continuum image configurations using the reported model parameters. We therefore adopted the corresponding published lens models in our analysis. PLCK G244.8$+$54.9 is the only exception. Its published lens model was derived using the \texttt{LENSTOOL} package \citep{Jullo2007, Canameras2017}, and we found that the reported model parameters do not reproduce the published lensed image configuration when implemented in \texttt{LENSTRONOMY}. This discrepancy indicates that the published LENSTOOL model cannot be directly transferred to the LENSTRONOMY framework. We therefore re-modeled the lens using the same high-resolution ALMA continuum data presented by \citet{Canameras2017}, and subsequently applied the resulting best-fit lens model to reconstruct the 380 GHz H$_2$O emission. Details of the adopted lens models for each source are presented in Section~A.4.

\subsection{The Source Models for the 380 GHz Emission}

For all sources considered in our lens modeling, we describe the
380 GHz H$_2$O emission using a S\'ersic profile
\citep[e.g.][]{bu13}. The model is characterized by seven parameters:
the source position relative to the primary lens
($\Delta\alpha_{\rm s}$ and $\Delta\delta_{\rm s}$), the intrinsic
flux density ($S_{\rm in}$), the S\'ersic index ($n_{\rm s}$), the
effective (half-light) radius ($r_{\rm eff}$), the ellipticity
($\epsilon_{\rm s}=1-b/a$), and the position angle
($\phi_{\rm s}$, measured east of north).

Because the 380 GHz emission is generally detected at relatively low
signal-to-noise ratios, our data do not provide sufficient constraints
to determine all seven S\'ersic parameters reliably. We therefore fix
the S\'ersic index and ellipticity at $n_{\rm s}=0.5$ and
$\epsilon_{\rm s}=0$, respectively, thereby reducing the number of free
parameters. Under these assumptions, the S\'ersic profile reduces to a
two-dimensional circular Gaussian, providing a simple parameterization
of the source size and position that is appropriate for the limited
S/N of our data.

To facilitate a direct comparison between the reconstructed 380 GHz
emission and dust continuum in the source plane, we also modeled the
continuum emission using our ALMA continuum data. Rather than fixing the
continuum source parameters to their published best-fit values, we used
the published continuum models as priors in the fitting. Although our
ALMA observations have substantially lower angular resolution than the
data used in the original lens-modeling studies, the reconstructed
continuum source distributions are in good agreement with the published
results when the same lens models are adopted.

Depending on the observed morphology, we adopt one or two Gaussian components 
to model the integrated 380 GHz emission. We then optimize the free parameters 
of both the continuum and 380 GHz source models through Bayesian inference 
using the Markov Chain Monte Carlo (MCMC) sampler implemented in \texttt{LENSTRONOMY}.

\begin{figure*}[t]
    \centering
    \includegraphics[
        width=\textwidth,
        height=0.22\textheight,
        keepaspectratio
    ]{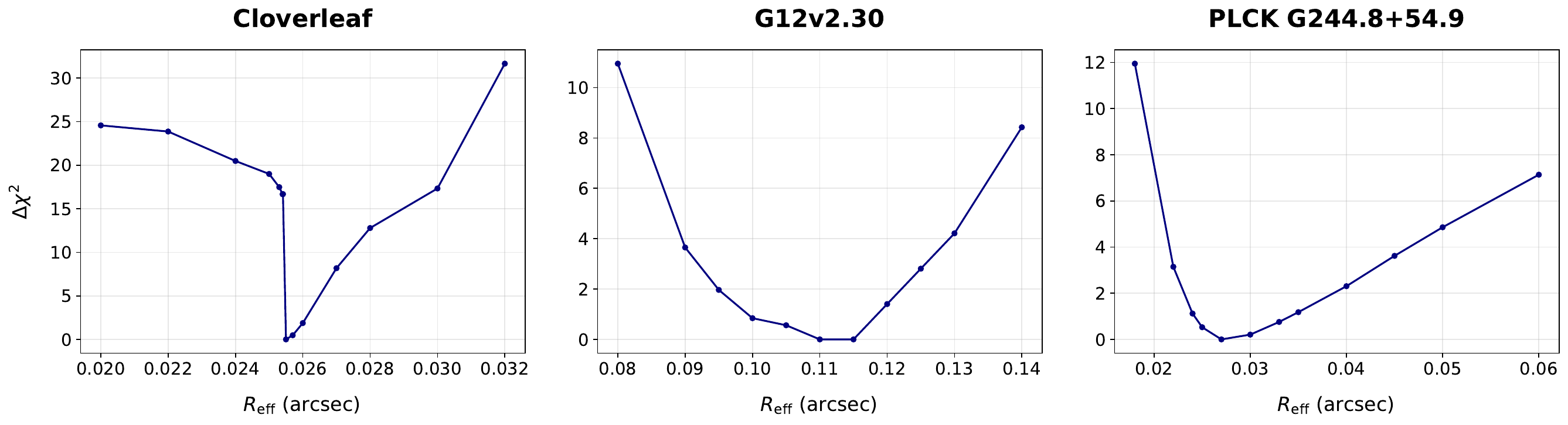}
    \caption{Distributions of $\Delta\chi^{2}$ as a function of the trial effective
radius $r_{\rm eff}$ for the Cloverleaf, G12v2.30, and
PLCK~G244.8$+$54.9. In each panel, the horizontal axis shows the
trial values of $r_{\rm eff}$ adopted in the lens modeling, while
the vertical axis shows the difference in $\chi^{2}$ relative to
the minimum value obtained from the fits
($\Delta\chi^{2}=\chi^{2}-\chi^{2}_{\rm min}$). }
    \label{fig:chi_square}
\end{figure*}

\subsection{The MCMC Fitting and Magnification Estimation}
For both the continuum and the 380 GHz H$_2$O emission, the model optimization begins with Particle Swarm Optimization (PSO), which efficiently identifies the high-likelihood region of the parameter space. The resulting best-fit parameters are then used to initialize Markov Chain Monte Carlo (MCMC) sampling, implemented with the \texttt{emcee} package \citep{Foreman-Mackey2013}, to explore the posterior probability distributions of the model parameters. The MCMC chains were run with sufficiently large numbers of walkers and sampling iterations to ensure convergence of the posterior distributions. Because the 380 GHz H$_2$O emission is detected at relatively low signal-to-noise ratios, noise fluctuations at SNR $\sim2$--3 can influence the likelihood calculation if included in the fitting. To minimize their impact, we apply an image-plane likelihood mask within \texttt{LENSTRONOMY}, such that only pixels with SNR $>3$ contribute to the likelihood evaluation. 

In our modeling, we found that the effective radius of the 380 GHz emission is generally poorly constrained by the present data because of the limited angular resolution and modest signal-to-noise ratios. Depending on the source, we adopted different strategies to constrain $r_{\rm eff}$ when the parameter could not be robustly determined directly from the MCMC sampling. For SPT0027$-$50 and SDP17b, we imposed physically motivated upper bounds on $r_{\rm eff}$ to facilitate convergence of the MCMC sampling. For G12v2.30, PLCK G244.8$+$54.9, and Cloverleaf, the effective radius was fixed at a series of trial values while all remaining parameters were optimized through MCMC sampling. The value of $r_{\rm eff}$ that produced the minimum reduced $\chi^{2}$ was adopted as the best-fit effective radius {\bf (see the $\Delta\chi^{2}$ distributions in Figure~\ref{fig:chi_square}).} To estimate a conservative uncertainty for the effective radius, we adopt the ranges in $r_{\rm eff}$ that satisfy $\Delta\chi^2\le4$, corresponding approximately to a $2\sigma$ confidence interval for a Gaussian likelihood. The details of these analyses will be presented in the following section, and a summary of the best-fit parameters is given in Table~\ref{tab:intrinsic_size}.

After the best-fit model for the 380 GHz emission is obtained, we compute the lensing magnification following the definition of \citet{bu13}. The uncertainty in the magnification was estimated through a parameter perturbation analysis. Starting from the best-fit source model, we recalculated the magnification after perturbing the source position ($\Delta{\alpha_{\rm s}}$, $\Delta{\delta_{\rm s}}$) and $r_{\rm eff}$ by their corresponding 1$\sigma$ uncertainties inferred from the MCMC analysis. We evaluated the magnification for a range of combinations of the perturbed source parameters and adopted the maximum deviation from the fiducial magnification as a conservative estimate of the uncertainty.

We caution that the lens-modeling results presented here should be
interpreted with care. Given the modest SNR and limited angular
resolution of our observations, our image-plane modeling necessarily
relies on simplified assumptions about the intrinsic H$_2$O source
structure. Consequently, the derived source sizes, positions, and magnifications should be regarded as
model-dependent estimates rather than definitive measurements.
More robust constraints will require higher-SNR, higher-angular-resolution
observations and preferably lens modeling performed directly in the
visibility plane \citep[e.g.][]{bu13, spilker2016}.

Finally, as an additional consistency check, we investigated whether the
inferred spatial offsets for our sources could arise from adopting different numbers
of source components in the lens modeling. Specifically, we repeated
the continuum modeling using a single source component for the three
systems whose continuum emission was originally modeled with two
components in previous studies. The resulting source-plane
distributions still exhibit substantial spatial offsets between the
continuum and H$_2$O emission, suggesting that these offsets are not
primarily caused by differences in the adopted source parameterizations.
We therefore retain the published continuum source models as the reference for evaluating
the spatial offsets between the H$_2$O and continuum emission.


\par
\medskip
\noindent
\hspace*{0.0 cm}%
\begin{minipage}{\columnwidth}
    \centering
    \includegraphics[
        width=\linewidth
    ]{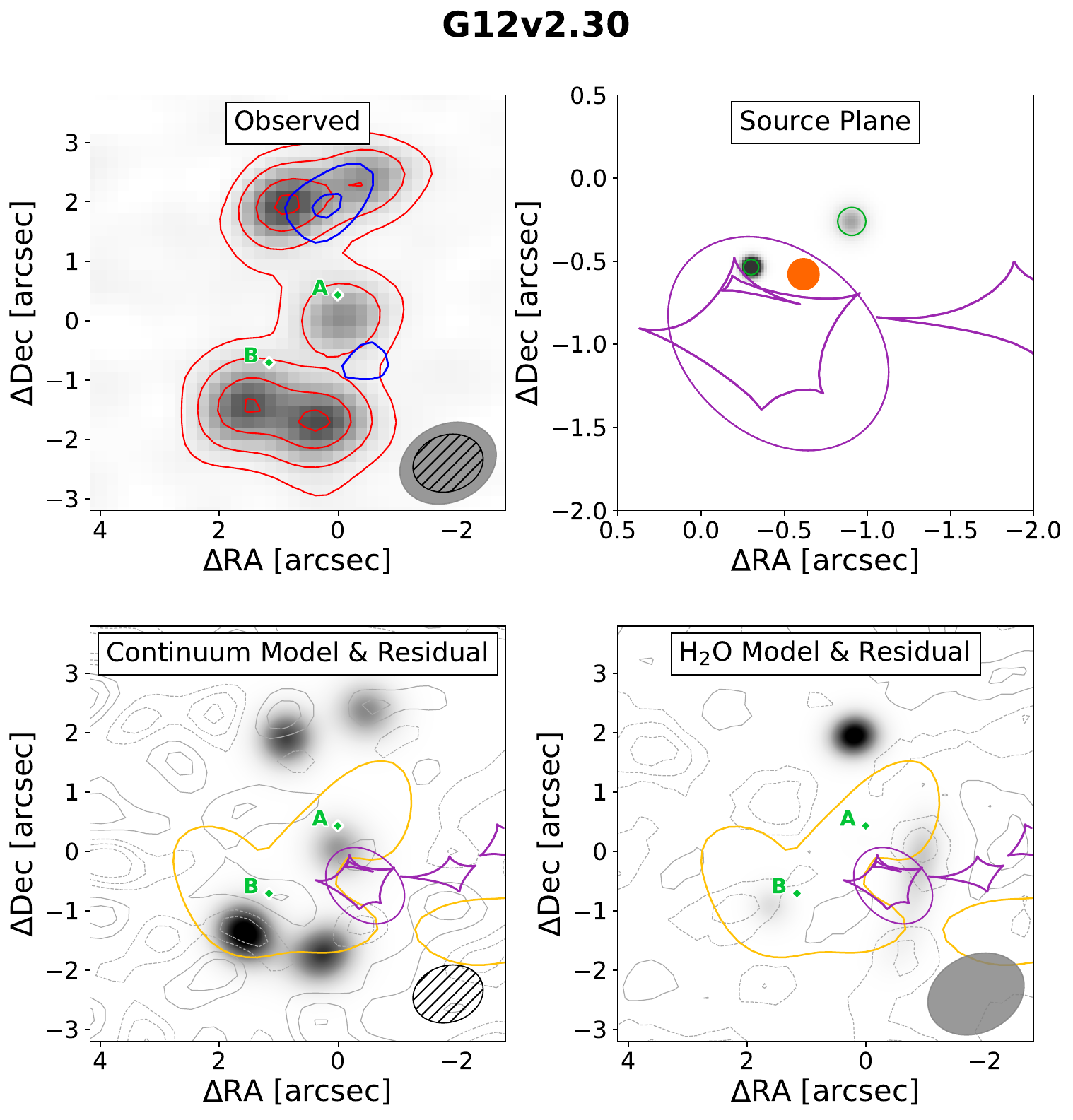}
    \captionof{figure}{Lens-modeling results and image-plane residuals for G12v2.30.
The top panels show the image- and source-plane distributions of the
continuum and 380 GHz H$_2$O emission, following the same conventions
as in Figure~\ref{fig:lensing_model_3sources}. The bottom panels show the model-predicted continuum
(left) and H$_2$O (right) emission in grayscale, convolved with a
$0\farcs8$ beam to illustrate the modeled lensed morphology. The solid
and dashed contours indicate positive and negative residuals,
respectively, at $1$, $2$, and $3\sigma$.}
    \label{fig:appendix_G12v2_30}
\end{minipage}
\medskip

\subsection{Notes for Individual Sources}

\subsubsection{G12v2.30}

The lens model was adopted from \citet{bu13}, who described the lensing
mass distributions of their sources using singular isothermal ellipsoid
(SIE) profiles. Although the overall lensed morphology in our data is
consistent with that seen in the 345 GHz SMA observations of
\citet{bu13}, differences in the relative brightnesses of the two
northern continuum clumps indicate that the published continuum source
model does not fully reproduce our ALMA continuum image obtained at
$\sim90$ GHz. We therefore re-fitted the continuum source model while
keeping the lens mass distribution fixed to that of \citet{bu13}. The
best-fit model indicates that the continuum emission consists of two
compact clumps separated by $\sim0\farcs7$ in the source plane
(Figure~\ref{fig:appendix_G12v2_30}).

The 380 GHz H$_2$O emission is well described by a single circular
Gaussian located between the two continuum components in the source
plane. The best-fit model yields an effective radius of
$r_{\rm eff}=0\farcs11\pm0\farcs02$ and a magnification factor of
$\mu_{\rm 380GHz}=8.1^{+1.7}_{-2.4}$. The corresponding physical
effective radius of the H$_2$O emission is $842\pm153$ pc. Despite its
relatively large intrinsic size, which is comparable to those of compact
star-forming regions in high-redshift galaxies, the reconstructed H$_2$O
emission is significantly displaced from both continuum components in
the source plane, indicating that the line emission traces a spatiallyD
distinct molecular component.

\raggedbottom

\subsubsection{PLCK G244.8$+$54.9}

\paragraph{\bf Lens re-modeling}

Since the published LENSTOOL model of \citet{Canameras2017} cannot be directly implemented in LENSTRONOMY, we re-modeled the lensing system using the same high-resolution ALMA continuum data presented by \citet{Canameras2017}. We modeled the lens mass distribution with an SIE and the continuum emission with two Sérsic components. Because the S{\'e}rsic indices cannot be well constrained by the available data, we fixed $n_{\rm s}=2.0$, approximately the median value reported by \citet{bu13}, and varied $n_{\rm s}$ between 1.0 and 3.0 to estimate the associated systematic uncertainty. This range encompasses the Sérsic indices measured for high-redshift lensed SMGs in \citet{bu13}. The best-fit model yields an Einstein radius of $\theta_{\rm E}=0\farcs69^{+0.10}_{-0.15}$ (Figure~\ref{fig:appendix_The_Ruby}), in good agreement with the value derived by \citet{Canameras2017} (i.e. $\theta_{\rm E}=0\farcs72\pm0\farcs06$).

\par
\medskip
\noindent
\hspace*{-0.0cm}%
\begin{minipage}{\columnwidth}
    \centering
    \includegraphics[width=\linewidth,trim = 10 10 0 0,clip]{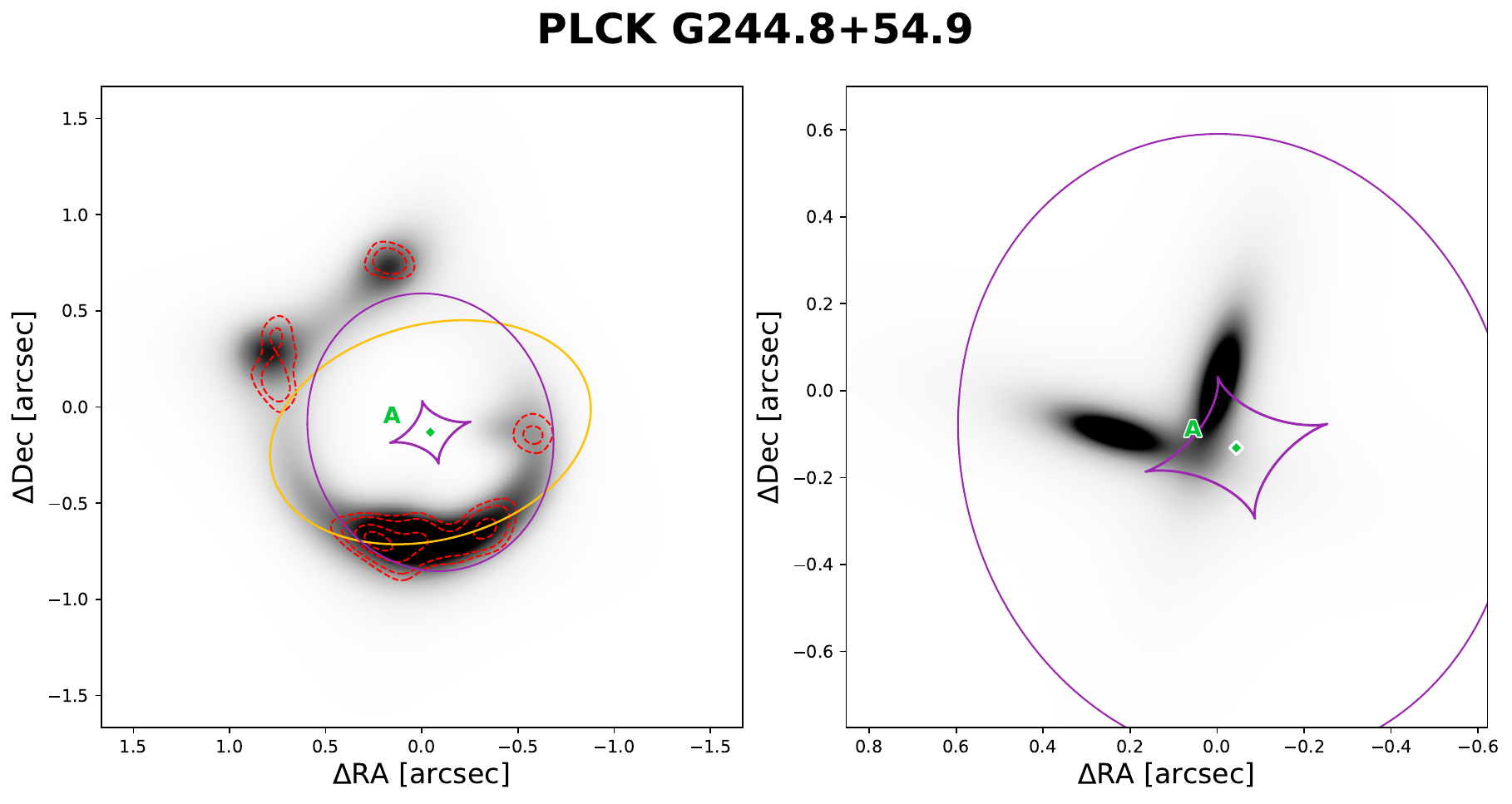}
    \captionof{figure}{Results of the lens modeling for PLCK G244.8$+$54.9 performed with
LENSTRONOMY using the high-resolution ALMA continuum data presented
by \citet{Canameras2017}. The left and right panels show the image-
and source-plane distributions of the continuum emission, respectively,
following the same conventions as Figure~\ref{fig:lensing_model_3sources}.}
    \label{fig:appendix_The_Ruby}
\end{minipage}
\medskip

\paragraph{\bf 380 GHz H$_2$O modeling}

Using the lens model derived above, the 380 GHz H$_2$O emission is well described by a single compact circular Gaussian located close to the lens caustic. The best-fit model yields an effective radius of $r_{\rm eff}=0\farcs03^{+0.02}_{-0.01}$, a magnification factor of $\mu_{\rm380GHz}=10.9^{+0.1}_{-0.1}$, and a corresponding intrinsic physical size of $236^{+157}_{-79}$ pc (Figure~\ref{fig:PLCK-G244.8+54.9}). The compact H$_2$O-emitting region is significantly displaced from both continuum components, indicating that the line emission arises from a localized molecular component distinct from the dominant dust-emitting component.

\par
\medskip
\noindent
\hspace*{-0.0cm}%
\begin{minipage}{\columnwidth}
    \centering
    \includegraphics[
        width=\linewidth
    ]{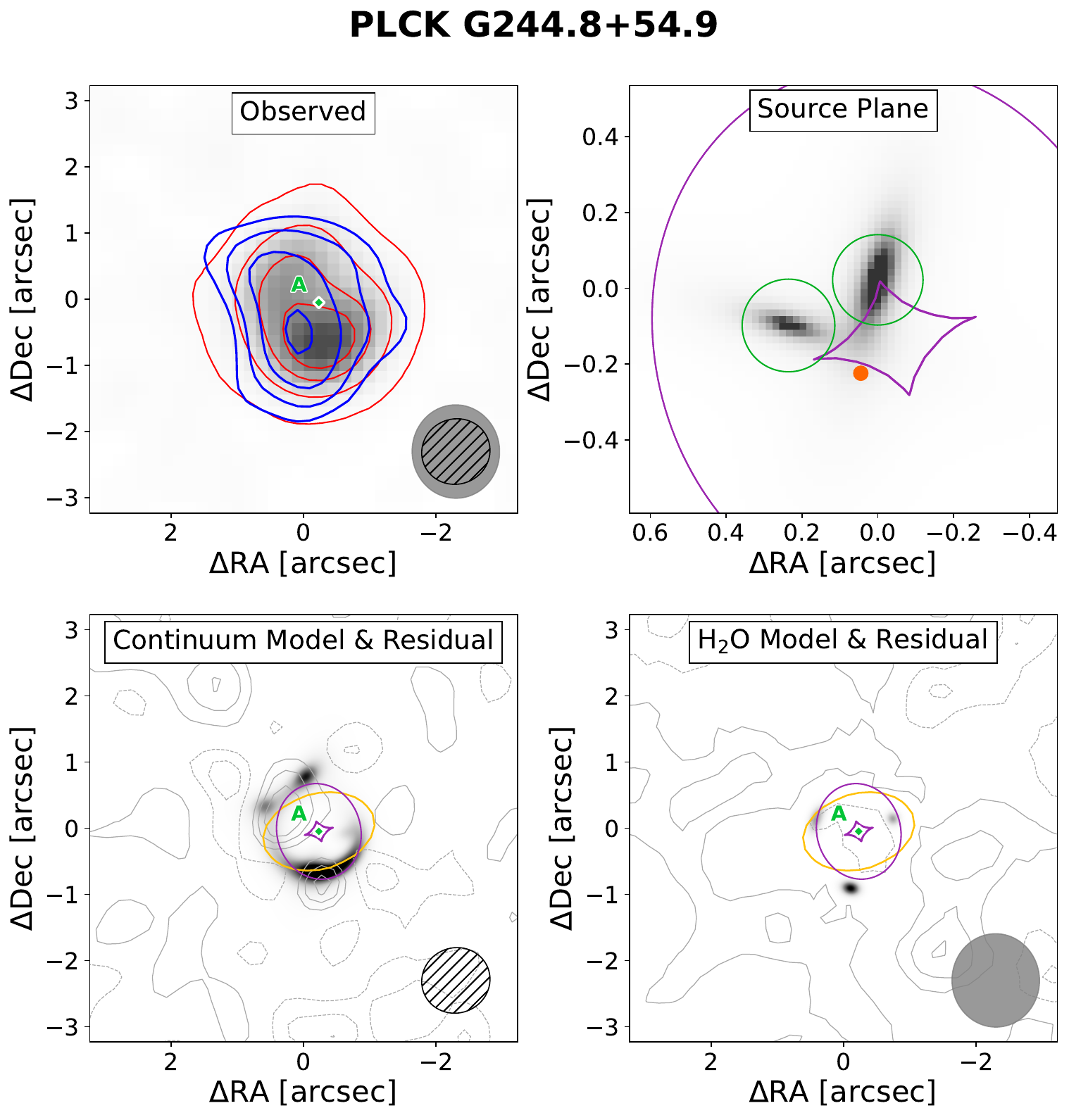}
    \captionof{figure}{Same as Figure~\ref{fig:appendix_G12v2_30}, but for PLCK G244.8$+$54.9. The model-predicted
continuum and H$_2$O images are convolved with a $0\farcs2$ beam to illustrate the modeled
lensed morphology.}
    \label{fig:PLCK-G244.8+54.9}
\end{minipage}
\medskip

\subsubsection{SPT0027$-$50}

The lens model for SPT0027$-$50 was adopted from \citet{spilker2016}, who described the lensing mass distributions of their sources with SIEs. We also adopted the continuum source model presented by these authors, which consists of two spatially separated S{\'e}rsic components with effective radii of $0\farcs142$ and $0\farcs057$, respectively. This model successfully reproduces the lensed dust continuum morphology observed in our ALMA data.

The 380 GHz H$_2$O emission is best described by a compact circular Gaussian located between the two dust continuum clumps (Figure~\ref{fig:appendix_SPT0027-50}). We found that the fitting converged only when an upper bound was imposed on
$r_{\rm eff}$. We therefore adopted the effective radius of the larger dust continuum component (0\farcs142) as a conservative upper bound to regularize the fitting. Under this constraint, the best-fit effective radius is $r_{\rm eff}=0\farcs011^{+0.002}_{-0.004}$, corresponding to a magnification factor of $\mu_{\rm380GHz}=4.9^{+0.6}_{-0.3}$ and an intrinsic physical size of $75\pm23$ pc. The highly compact H$_2$O
emission and its location between the two dust continuum components
indicate that it traces a localized molecular component distinct from
the dominant dust-emitting regions.

\par
\medskip
\noindent
\hspace*{-0.0cm}%
\begin{minipage}{\columnwidth}
    \centering
    \includegraphics[
        width=\linewidth
    ]{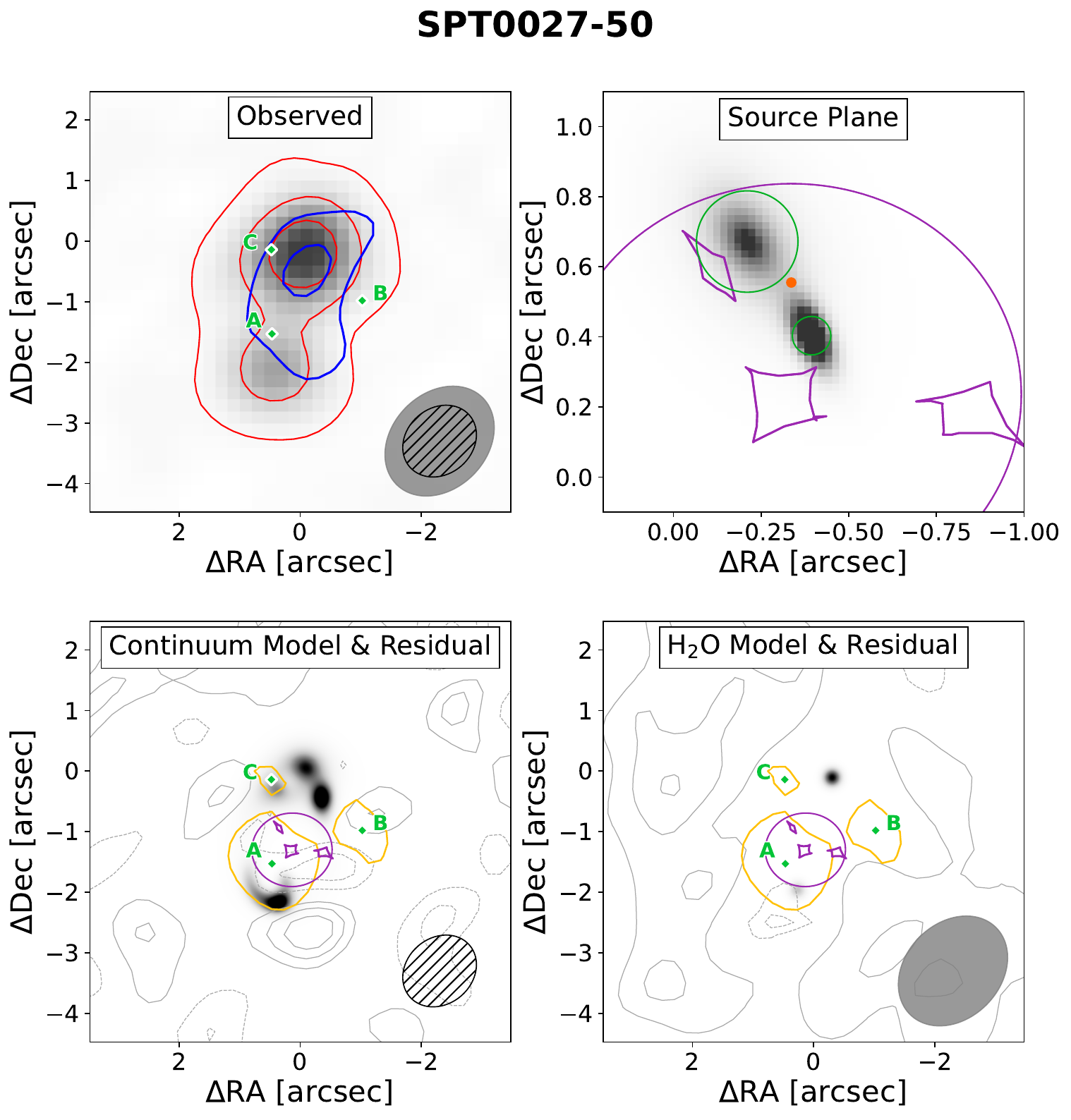}
    \captionof{figure}{Same as Figure~\ref{fig:PLCK-G244.8+54.9}, but for SPT0027$-$50.}
    \label{fig:appendix_SPT0027-50}
\end{minipage}

\medskip

\subsubsection{Cloverleaf}

The lens model for the Cloverleaf quasar was adopted from \citet{zhang2023}, who described the lensing mass distribution as a power-law ellipsoid. We also adopted the continuum source model from these authors, as it successfully reproduces the lensed dust continuum observed in our ALMA continuum image. The 380 GHz H$_2$O emission is well described by a compact circular Gaussian that is significantly offset from the dust continuum emission in the source plane (Figure~\ref{fig:appendix_Cloverleaf}). The best-fit model yields an effective radius of $r_{\rm eff}=0\farcs026^{+0.001}_{-0.001}$ and a magnification factor of $\mu_{\rm380GHz}=13.7^{+1.1}_{-0.6}$. The corresponding physical effective radius is $209^{+7}_{-7}$ pc. The highly compact H$_2$O emission and its significant offset from the dust continuum emission indicate that it traces a localized molecular component distinct from
the dominant dust-emitting regions.

\begin{figure}
    \centering
    \hspace*{-0.0cm}
    \includegraphics[width=1\linewidth]{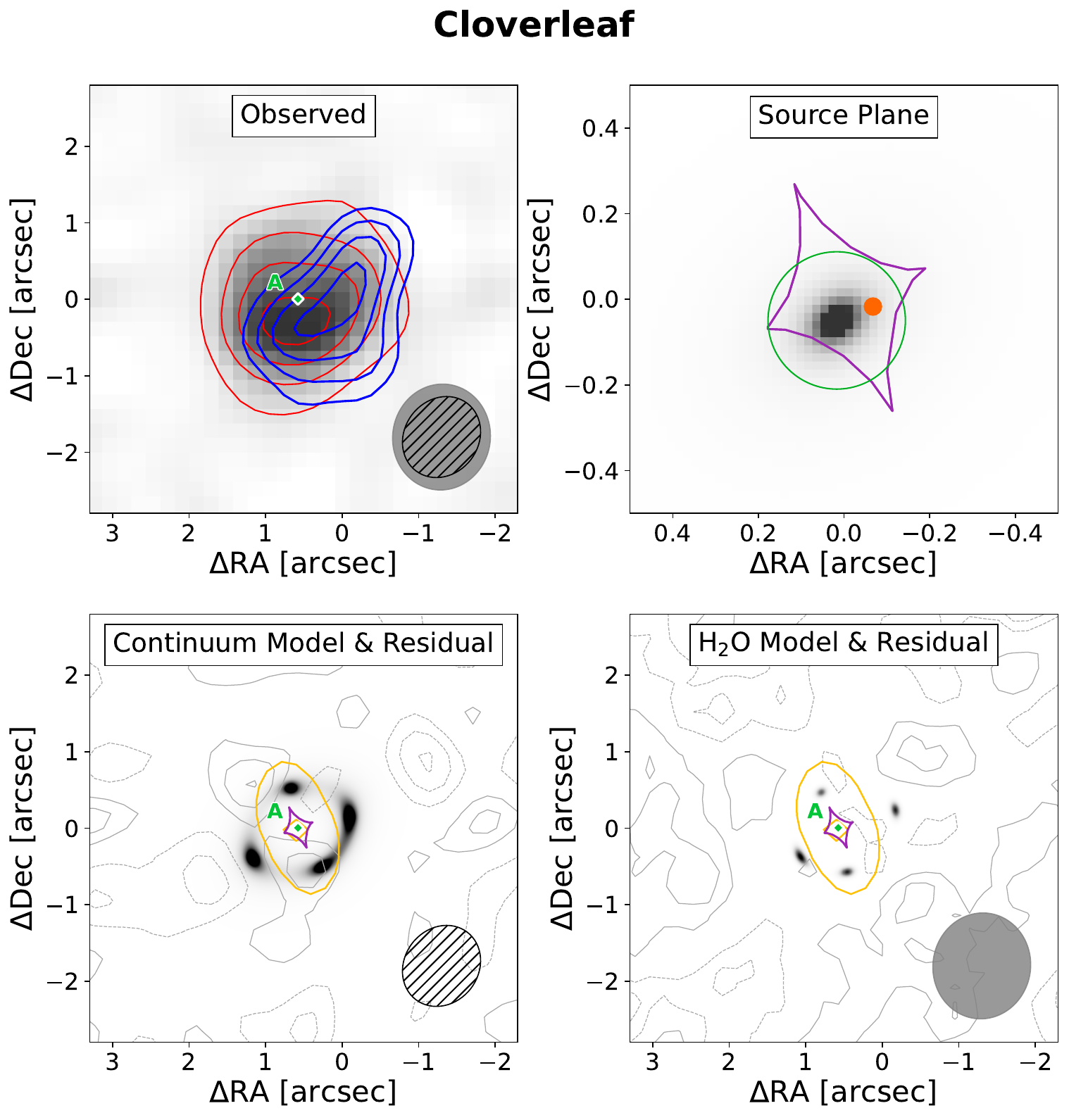}
    \caption{Same as Figure~\ref{fig:PLCK-G244.8+54.9}, but for Cloverleaf}
    \label{fig:appendix_Cloverleaf}
\end{figure}

\subsubsection{SDP17b}

The lens model for SDP17b was adopted from \citet{bu13}, who modeled
the lens mass distributions of their sources with SIEs. We also adopted
their continuum source model, which successfully reproduces the lensed
dust continuum morphology observed in our ALMA data. We found that a
single Gaussian component cannot reproduce the secondary H$_2$O clump
located northwest of the dominant emission. We therefore modeled the
380 GHz H$_2$O emission with two Gaussian components.

Our preliminary modeling indicates that the weaker northwestern H$_2$O
component lies relatively far from the lens caustic and is therefore
only modestly magnified ($\mu\sim1.4$). Given the sensitivity and angular
resolution of our observations, its intrinsic source size cannot be
reliably constrained. We therefore fitted only the effective radius of
the dominant H$_2$O component, while adopting a conservative upper bound
for the weaker component. Since the weaker component is unresolved in
the MOM0 map, we adopted an upper bound based on the limiting resolution ($d_{\rm lim}$), defined as the minimum Gaussian FWHM that can be resolved by the observations, following Equation~(40) of \citet{Lobanov2005}. Using the synthesized beam size of $1\farcs4\times1\farcs1$ of the MOM0 map and an SNR of $\sim4$, we obtain $d_{\rm lim} \approx 0\farcs6$. Since a Gaussian component larger than this resolution limit would be expected to be resolved, we adopt $d_{\rm lim}$ as a conservative upper bound on the FWHM of the unresolved component. For a circular Gaussian, this corresponds to an effective radius of $r_{\rm eff}=d_{\rm lim}/2=0\farcs3$, which we adopt as the upper bound in our modeling.

For the dominant H$_2$O component, the best-fit model yields an effective radius of
$r_{\rm eff}=0\farcs047^{+0.050}_{-0.025}$,
a magnification factor of
$\mu_{\rm380GHz}=3.5^{+0.9}_{-0.7}$,
and a corresponding intrinsic physical size of
$389^{+416}_{-206}$ pc.
Although this size is comparable to that of compact star-forming regions, the dominant H$_2$O component is significantly displaced from the dust continuum emission and remains substantially more compact, suggesting that the physical origin of the 380 GHz H$_2$O emission may be more complex than expected for the dominant star-forming component alone.

\hspace*{-0.0cm}%
\begin{minipage}{\columnwidth}
    \centering
    \includegraphics[
        width=\linewidth
    ]{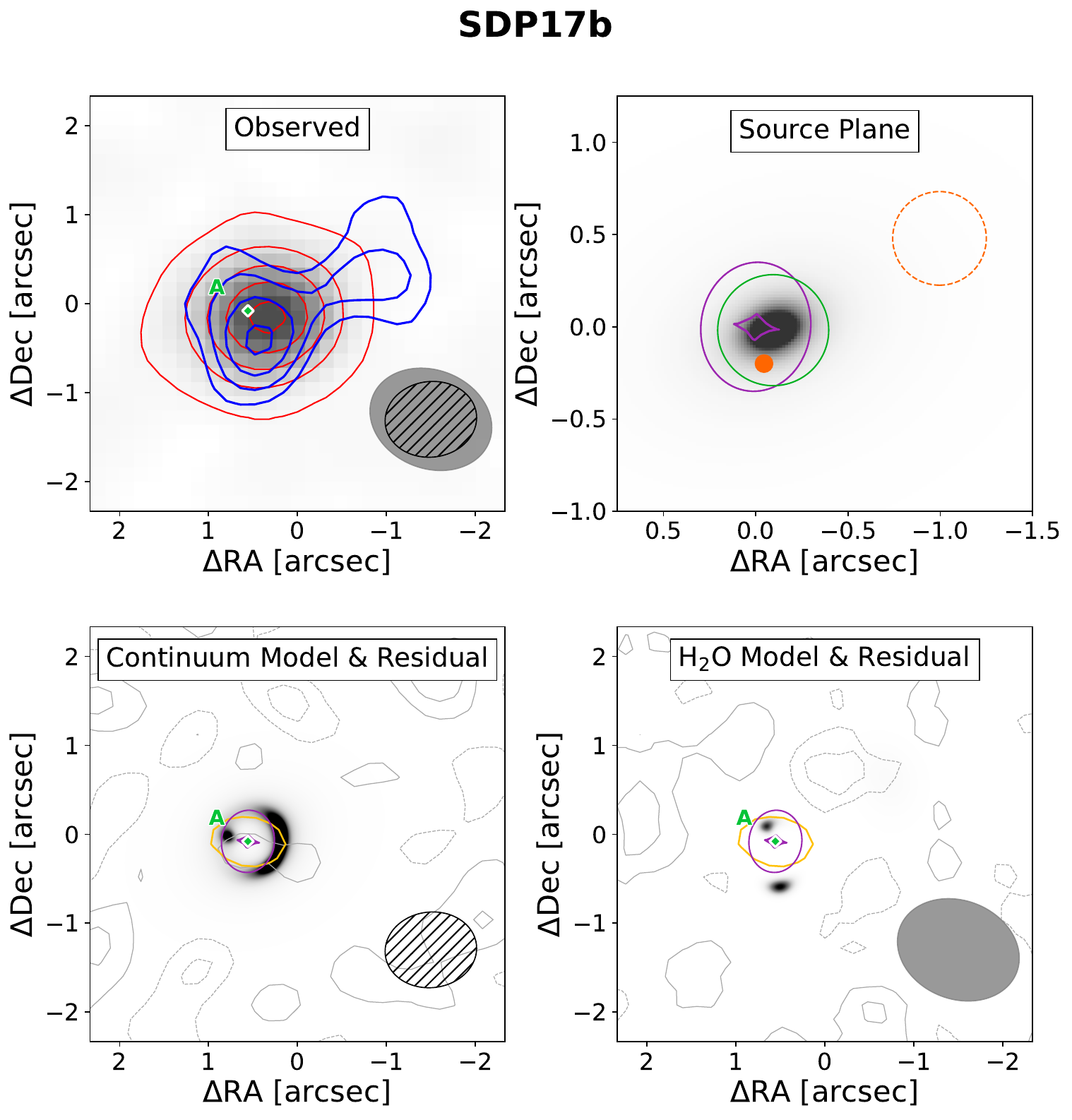}
    \captionof{figure}{Same as Figure~\ref{fig:PLCK-G244.8+54.9}, but for SDP17b}
    \label{fig:appendix_SDP17b}
\end{minipage}

\medskip


\section*{Acknowledgements}

This publication is supported by Ministry of Science and Technology, R.O.C. under the project 115-2112-M-110-018. This paper makes use of the following ALMA data: ADS/JAO.ALMA\#2022.1.00172.S. ALMA is a partnership of ESO (representing its member states), NSF (USA) and NINS (Japan), together with NRC (Canada), NSTC and ASIAA (Taiwan), and KASI (Republic of Korea), in cooperation with the Republic of Chile. The Joint ALMA Observatory is operated by ESO, AUI/NRAO and NAOJ. In this paper, we made use of NASA's Astrophysics Data System Bibliographic Services, and the NASA/IPAC Extragalactic Database (NED) which is operated by the Jet Propulsion Laboratory, California Institute of
Technology, under contract with the National Aeronautics and Space Administration. In addition, this work also makes use of the cosmological calculator described in \citet{wright06}. R. Ca$\tilde{\rm n}$ameras acknowledges support from the French government under the France 2030 investment plan, as part of the Initiative d’Excellence d’Aix-Marseille Université - A*MIDEX (AMX-23-CEI-088).\\\\\\\\\\\\\\\\\\\\\\\\\\

\bibliography{maser_bibliography}{}
\bibliographystyle{aasjournalv7}



\end{document}